\pdfoutput=1
\PassOptionsToPackage{nameinlink}{cleveref}
\documentclass[a4paper,USenglish,cleveref,numberwithinsect]{lipics-v2021}
\hideLIPIcs
\nolinenumbers
\makeatletter
\let\@oddfoot\@empty
\makeatother

\usepackage{etoolbox,placeins,booktabs,array,mathtools}
\usepackage{tikz}
\usetikzlibrary{arrows.meta,positioning,calc,fit,decorations.pathreplacing}
\definecolor{ink}{HTML}{223649}
\definecolor{blueink}{HTML}{1D5478}
\definecolor{orangeink}{HTML}{A3411E}
\definecolor{tealink}{HTML}{116B61}

\usepackage[ruled,lined,linesnumbered,noend]{algorithm2e}
\makeatletter
\patchcmd{\@algocf@start}{-1.5em}{0pt}{}{}
\makeatother
\SetKw{Return}{return}
\SetKwFor{ParFor}{parallel for}{do}{end}
\SetKwInput{In}{Input}
\SetKwInput{Out}{Output}
\SetAlFnt{\small}
\SetAlCapFnt{\small}
\SetAlCapNameFnt{\small}
\SetAlgoCaptionSeparator{. }
\crefname{section}{Section}{Sections}
\crefname{theorem}{Theorem}{Theorems}
\crefname{lemma}{Lemma}{Lemmas}
\crefname{proposition}{Proposition}{Propositions}
\crefname{corollary}{Corollary}{Corollaries}
\crefname{algorithm}{Algorithm}{Algorithms}
\crefname{figure}{Figure}{Figures}
\crefname{table}{Table}{Tables}
\crefname{example}{Example}{Examples}
\AtBeginEnvironment{theorem}{\samepage}
\AtBeginEnvironment{lemma}{\samepage}
\AtBeginEnvironment{proposition}{\samepage}
\AtBeginEnvironment{definition}{\samepage}
\newcommand{\myparagraph}[1]{\par\addvspace{.4\baselineskip}\noindent\textbf{#1.}\enspace}
\theoremstyle{plain}
\newtheorem{mainresult}{Theorem}
\crefname{mainresult}{Theorem}{Theorems}
\Crefname{mainresult}{Theorem}{Theorems}
\AtBeginEnvironment{mainresult}{\samepage}

\newcommand{\opt}{\operatorname{opt}}
\newcommand{\sepwalk}{\textnormal{\scshape Separate}}
\newcommand{\Lo}{\mathcal L}
\newcommand{\Hi}{\mathcal H}
\newcommand{\rows}{\mathcal A}
\newcommand{\cols}{\mathcal C}
\newcommand{\ltrow}[1]{\prec_{#1}}
\newcommand{\test}{\textnormal{\scshape AtMost}}
\newcommand{\setof}[2]{\{\,#1\mid #2\,\}}
\newcommand{\smawk}{\textnormal{\scshape Smawk}}
\newcommand{\submat}[2]{M[#1,#2]}
\newcommand{\tightlog}[1]{\lceil\log_2(#1)\rceil}
\newcommand{\prune}{\textnormal{\scshape Prune}}

\title{Optimal Deterministic Parallel Search\texorpdfstring{\\}{ }in Totally Monotone Matrices}
\titlerunning{Deterministic Parallel Search in Totally Monotone Matrices}
\author{Xiangyun Ding}{University of California, Riverside, USA\and \url{https://xindubawukong.github.io/}}{xding047@ucr.edu}{}{}
\authorrunning{X. Ding}
\Copyright{Xiangyun Ding}
\AtBeginDocument{\hypersetup{pdfsubject={Parallel algorithms for row minima in totally monotone matrices},pdfauthor={Xiangyun Ding}}}

\begin{document}
\raggedbottom
\DontPrintSemicolon
\maketitle
\begin{abstract}
We find all row minima of a fully defined $r\times c$ totally monotone matrix deterministically in $O(N)$ work and $O(\log N)$ span, where $N=r+c$.
Both bounds are optimal in the binary fork-join model with constant-time entry access, one initial task, and explicit output.
A CREW PRAM simulation uses $O(N)$ work and $O(\log^2 N)$ time, answering a question of Raman and Vishkin (SODA 1994).

Two columns can exchange order at most once.
A binary tree walk finds an approximate median of the switch positions in linear work.
Using this walk to eliminate columns gives a first algorithm with $O(N)$ work and $O(\log^2 N)$ span.
For logarithmic span, we use the walk to index blocks of polylogarithmic width.
For a block with $n$ rows and $m$ columns, construction takes $O(m)$ work and $O(\log n)$ span. A row query takes $O(\log n)$ work and $O(\log\log n)$ span.
These queries locate the boundaries between winning blocks. We solve the remaining small matrices in parallel.

As an application, we solve convex generalized least-weight subsequence in $O(n)$ work and $O(k\log(1+n/k))$ span for $n$ states and predecessor tree depth $k$ under rightmost ties.
We prove a matching worst-case span lower bound for deterministic linear-work algorithms with a scalar black-box update in the strict binary fork-join model.
\end{abstract}

\section{Introduction}
\label{sec:intro}

Given constant-time access to the entries of an $n\times n$ matrix, we seek a minimum in each row.
Call the rightmost minimizing column the \emph{winner} of that row.
The matrix is \emph{monotone} if the winners never move left as we scan the rows from top to bottom.

Monotonicity suggests a parallel algorithm.
Find the middle row's winner $j$ by parallel reduction.
Recurse in parallel on the rows above with columns up to $j$ and the rows below with columns from $j$ onward.
The span is $O(\log^2 n)$. The $O(n\log n)$ work bound is tight for monotone matrices~\cite[Section~3]{smawk}.

A matrix is \emph{totally monotone} if every submatrix is monotone.
In particular, among any two columns, once the right column wins it continues to win on all later rows.
Aggarwal, Klawe, Moran, Shor, and Wilber~\cite{smawk} used this property to find all winners in $O(n)$ work.
Their algorithm, \smawk{}, maintains a stack whose next comparison depends on the previous outcome.

Raman and Vishkin~\cite[Section~4, p.~621]{raman} achieved linear work and polylogarithmic time with high probability.
They asked whether a deterministic algorithm could match these bounds.
Bradford, Fleischer, and Smid~\cite{bfs} achieved deterministic polylogarithmic time with $O(n\sqrt{\log n})$ work.
We obtain linear work and logarithmic span (\cref{tab:prior}).

\begin{table}[!htb]
\centering
\caption{Bounds for square matrices and fixed $\varepsilon>0$. Boldface indicates our results. In rows marked w.h.p., both bounds hold with high probability. All other bounds are deterministic.}
\label{tab:prior}
\small
\begin{tabular*}{\linewidth}{@{\extracolsep{\fill}}llll@{}}
\toprule
Algorithm & Model & Work & Time or span\\
\midrule
\smawk~\cite{smawk} & Sequential & $O(n)$ & $O(n)$\\
Aggarwal and Park~\cite{tradeoff} & CREW PRAM & $O(n)$ & $O(n^\varepsilon)$\\
Atallah and Kosaraju~\cite{atallah} & EREW PRAM & $O(n\log n)$ & $O(\log n)$\\
Raman and Vishkin~\cite{raman} & EREW PRAM & $O(n)$ & $O(\log n)$~w.h.p.\\
Raman and Vishkin~\cite{raman} & CRCW PRAM & $O(n)$ & $O(\log\log n)$~w.h.p.\\
Bradford, Fleischer, and Smid~\cite{bfs} & CREW PRAM & $O(n\sqrt{\log n})$ & $O(\log n\,(\log\log n)^2)$\\
\midrule
\textbf{Basic search (\cref{thm:basic})} & \textbf{Binary fork-join} & \boldmath$O(n)$ & \boldmath$O(\log^2 n)$\\
\textbf{Optimal search (\cref{thm:main})} & \textbf{Binary fork-join} & \boldmath$O(n)$ & \boldmath$O(\log n)$\\
\textbf{PRAM simulation (\cref{cor:crew})} & \textbf{CREW PRAM} & \boldmath$O(n)$ & \boldmath$O(\log^2 n)$\\
\bottomrule
\end{tabular*}
\end{table}
\FloatBarrier

\subsection{Main results}
\label{sec:contributions}

For a fully defined $r\times c$ matrix, let $N=r+c$.
Our bounds are deterministic and worst-case in the binary fork-join model with constant-time entry access.
We return each winning column and its value.
The convention above is the convex orientation. Reversing the columns handles the concave orientation with leftmost ties (\cref{sec:witness}).

\begin{mainresult}[Basic search]\label{thm:basic}
All row winners of an $r\times c$ totally monotone matrix can be found in
$O(N)$ work and $O(\log^2 N)$ span.
\end{mainresult}

The basic algorithm searches a fixed set of rows and interpolates between them.
In the faster algorithm, we need to prepare for queries before we know which rows will be requested.
For a narrow matrix, we can do this with work linear in the number of columns alone.

\begin{mainresult}[Row-minimum queries]\label{thm:index}
Let $L=\lceil\log_2(n+1)\rceil$ and fix a constant $\alpha>0$.
For an $n\times m$ totally monotone matrix with $1\le m\le L^\alpha$, we can construct an $O(m)$-word index in $O(m)$ work and $O(L)$ span.
Given the index and access to the matrix, a query for any row returns its minimum and winning column in $O(L)$ work and $O(\log(L+1))$ span.
\end{mainresult}

We use one such index per block of consecutive columns.
Once we know which rows each block wins, we apply \cref{thm:basic} to small batches of these rows within that block.

\begin{mainresult}[Optimal search]\label{thm:main}
All row winners of an $r\times c$ totally monotone matrix can be found in
$O(N)$ work and $O(\log N)$ span.
Both bounds are optimal for one initial task and explicit output.
\end{mainresult}

We prove the lower bounds in \cref{prop:lower}.
On a CREW PRAM, the algorithm takes $O(\log^2 N)$ time with $O(N)$ processor-time product (\cref{cor:crew}).

\subsection{Algorithm overview}
\label{sec:idea}

\myparagraph{A common comparison problem}
Consider an $n\times n$ matrix.
The \emph{threshold} of a column pair is the number of initial rows on which its left column wins.
Finding the thresholds of $\lfloor n/2\rfloor$ pairs separately by binary search can cost $\Theta(n\log n)$ work.
We need only a boundary $s$ with a constant fraction of the thresholds on each side, counting ties on both sides.
\Cref{sec:walk} finds this \emph{approximate median} in linear work.
Each pair guides one step of a shared binary tree walk.

\myparagraph{Eliminating columns on selected rows}
In \cref{sec:basic} we select regularly spaced rows called \emph{anchors}.
We group consecutive column pairs into blocks and find one approximate median per block on the anchors.
Suppose two blocks report the same boundary $s$.
The earlier block lists pairs whose right columns lose before $s$.
The later block lists pairs whose left columns lose from $s$ onward.
For each match between the two lists, one more comparison eliminates one of the four columns on all anchors.
We search the surviving columns and interpolate between anchors using the original columns.

\myparagraph{From deletions to an index}
Each round of elimination waits for the preceding round to finish.
In \cref{sec:localchoice} we avoid matching blocks.
One median already rules out some columns above its boundary and others below.
We store separate candidate lists for different row intervals.
By sampling rows, we shorten the walks while ensuring that every recursive call substantially reduces the row count or the column count.

\myparagraph{Finding the winning blocks}
Even querying just the winning block on every row would give only an $O(n\log n)$ work bound.
\Cref{sec:grid} exploits the fact that each block wins a single interval of rows, possibly empty.
One recursive call searches sampled rows to bound the interval endpoints.
Concurrent calls on disjoint groups of blocks tell us how to compare the groups at any row.
Together these answers let us locate the exact endpoints and finish with the batch searches of \cref{thm:basic}.

\myparagraph{Applications}
In convex generalized least-weight subsequence (GLWS), solving a row reveals a new column of transition costs.
\Cref{sec:applications} shows how to discover the next layer of states using static matrix searches.
We also give applications to min-plus products, geometry, matrix-chain ordering, and graph cuts.
\FloatBarrier

\section{Background and Related Work}
\label{sec:background}

\subsection{Total monotonicity and the computational model}
\label{sec:witness}

Let $M$ have $r$ rows and $c$ columns, numbered from zero, and write $N=r+c$.
We use Galil and Park's terminology~\cite{galilpark}, transposed from column to row minima.
A matrix is \emph{convex totally monotone} if for all rows $i<i'$ and columns $a<b$,
\[
      M(i,a)\ge M(i,b)\quad\Longrightarrow\quad M(i',a)\ge M(i',b).
\]
Replacing both inequalities by $\le$ defines the \emph{concave} orientation.
Some references, including Chan~\cite[Section~1]{chan}, interchange the two names.

In the convex case we minimize the key $(M(i,j),-j)$ lexicographically.
Thus the right column wins a tie, as required to apply the implication even at equality.
In the concave case we reverse the columns by accessing $\widehat M(i,j)=M(i,c-1-j)$.
This matrix satisfies the convex condition, and its rightmost winner $j$ maps to the leftmost original winner $c-1-j$.
Each access still takes constant time.
We henceforth describe the algorithms in the convex orientation.

Write $a\ltrow{i}b$ if column $a$ beats column $b$ on row $i$ under the chosen tie rule.
For $a<b$ and $i<i'$, the convex condition and its contrapositive give
\begin{equation}
 \underbrace{b\ltrow{i}a\ \Longrightarrow\ b\ltrow{i'}a}_{\text{the right column wins downward}}
 \qquad\qquad
 \underbrace{a\ltrow{i'}b\ \Longrightarrow\ a\ltrow{i}b}_{\text{the left column wins upward}} .
 \label{eq:tm}
\end{equation}
On any fixed subset of columns, a move from winner $b$ to winner $a<b$ would violate \eqref{eq:tm}.
Conversely, nondecreasing winners in every two-column submatrix imply \eqref{eq:tm}.

\myparagraph{Model and conventions}
The computation starts with one task. Each binary fork creates two tasks, and the continuation waits for both to finish.
Work counts all instructions, including forks and joins. Span counts the instructions on a longest dependency path.
We allow concurrent reads and require exclusive writes.
Our algorithms order conflicting accesses by control dependencies.
An entry probe, a comparison, or an arithmetic operation on $O(\log N)$-bit indices, including division and shifts, costs constant time.
Balanced trees implement reductions, prefix scans, and stable compaction of $q$ items in $O(q)$ work and $O(\log(q+1))$ span.
For instance, the number of surviving columns preceding a survivor gives its new position.

A submatrix uses ordered lists of row and column indices.
Row and column positions in each list start at zero.
Intervals include both endpoints unless specified otherwise.
When we partition a column list into \emph{slabs} of width $d$, each slab consists of $d$ consecutive positions except possibly a shorter final slab.
We write $\log$ for the base-two logarithm and take logarithmic factors in asymptotic bounds to be at least one.
For an $n$-row input we use $L=\tightlog{n+1}$, the number of bits in $n$.
This parameter stays fixed within each index and its recursive calls.

\myparagraph{Comparing models}
We express the row-maxima results in \cref{tab:prior} as row-minima results by reversing the key order.
PRAM work is the processor-time product.
EREW requires exclusive reads and writes, CREW allows concurrent reads, and CRCW also allows concurrent writes.
To simulate $T$ EREW steps on $P$ processors, use a balanced tree of binary forks and joins at each step.
This costs $O(PT)$ work and $O(T\log(P+1))$ span.
For the randomized EREW algorithm in \cref{tab:prior} this gives $O(n)$ work and $O(\log^2 n)$ span with high probability.
\Cref{sec:prior} discusses concurrent writes.

\begin{proposition}[Work and span lower bounds]\label{prop:lower}
In the entry-oracle model with one initial task and an explicit array of $r$ output indices, any correct deterministic binary fork-join algorithm requires $\Omega(N)$ work and $\Omega(\log N)$ span in the worst case.
\end{proposition}
\begin{proof}
Writing the output takes $\Omega(r)$ work.
For $c\ge2$, run the algorithm on the all-zero matrix.
If some column goes unqueried, set all its entries to $-1$ in one completion and to $1$ in another.
Each completion has identical rows and is totally monotone.
The probe answers agree, but the sets of minimizing columns are disjoint.
Thus at least $c$ probes are necessary.
Together these bounds give $W=\Omega(r+c)$, also for $c=1$.

Every instruction has at most two control successors, regardless of how many tasks read the same word.
At most $2^j$ instructions are reachable from the first instruction along paths of exactly $j$ control edges.
For span $S$, every instruction is reachable within $S-1$ edges.
Hence $W\le\sum_{j=0}^{S-1}2^j=2^S-1$, giving $S\ge\log(W+1)$.
\end{proof}

\subsection{Column reduction and interpolation in SMAWK}
\label{sec:smawk}

Given $r$ rows and $c$ columns, \smawk{} first reduces the matrix to at most $r$ columns while preserving every row winner~\cite[Section~4]{smawk}.
It then solves the odd-numbered rows recursively and interpolates the even-numbered rows.
We describe the reduction in detail because the same two comparisons that justify a stack deletion will guide our parallel algorithm.

\myparagraph{Column reduction}
The procedure \textsc{Reduce} scans the columns from left to right, maintaining an initially empty stack $S$.
When column $j$ arrives, compare it with the top column $S[k]$ if the stack is nonempty.
The comparison takes place on \emph{row $k$}, where $k=|S|-1$.
If $j$ wins, pop $S[k]$ and repeat with the new top and its row.
Stop when the stack is empty or the top wins.
Push $j$ if $|S|<r$ and discard it otherwise.

To justify a pop, consider how $S[k]$ entered the stack.
If $k>0$, it lost to $S[k-1]$ on row $k-1$.
Since $S[k-1]$ lies to its left, \eqref{eq:tm} rules out $S[k]$ on all rows above $k$.
For $k=0$ there are no such rows.
The incoming column $j$ lies to the right of $S[k]$, so beating $S[k]$ on row $k$ rules it out on every row from $k$ onward.
Together the two losses cover all rows.
If comparisons stop with a full stack, the top beats $j$ on the last row $r-1$ and lies to its left, so $j$ loses everywhere.

\begin{figure}[htb]
\centering
\begin{tikzpicture}[x=1cm,y=1cm,font=\small]
  \foreach \y/\lbl in {0/anchor 0,-.61/omitted,-1.22/anchor 1}{
    \node[anchor=east,font=\footnotesize\sffamily] at (-.53,\y) {\lbl};
  }
  \foreach \x/\lbl in {0/a,1/u,2/v,3/d}{
    \node at (\x,.57) {$\lbl$};
  }
  \foreach \y in {0,-1.22}{
    \fill[blueink!7,rounded corners=1.7pt] (-.43,\y-.26) rectangle (3.43,\y+.26);
  }
  \draw[ink!40,dashed] (1.5,.35)--(1.5,-1.55);
  \foreach \x/\y/\v in {0/0/0,1/0/1,2/0/4,3/0/9,0/-.61/1,1/-.61/0,2/-.61/1,3/-.61/4,0/-1.22/9,1/-1.22/4,2/-1.22/1,3/-1.22/0}{
    \node[text=ink] at (\x,\y) {$\v$};
  }
  \foreach \x/\y in {0/0,3/-1.22}{\draw[blueink,thick] (\x,\y) circle (.21);}
  \draw[orangeink,thick] (1,-.61) circle (.21);
  \draw[ink!30] (4.03,.69) -- (4.03,-1.54);
  \node[anchor=west,font=\footnotesize\sffamily\bfseries,text=ink] at (4.5,.57) {Comparisons with column $u$};
  \node[anchor=west,text=blueink] at (4.5,0) {$a\ltrow{0}u$};
  \node[anchor=west] at (6.32,0) {since $0<1$};
  \node[anchor=west,text=orangeink] at (4.5,-.61) {\emph{Column $u$ wins this row}};
  \node[anchor=west,text=blueink] at (4.5,-1.22) {$v\ltrow{1}u$};
  \node[anchor=west] at (6.32,-1.22) {since $1<4$};
\end{tikzpicture}
\caption{The entries are $(x-j)^2$ for $x=0,1,3$ from top to bottom and $j=0,1,2,3$ from left to right. Circles mark row minima. Column $u$ loses on both shaded rows (anchors 0 and 1) but wins the omitted row.}
\label{fig:four}
\end{figure}
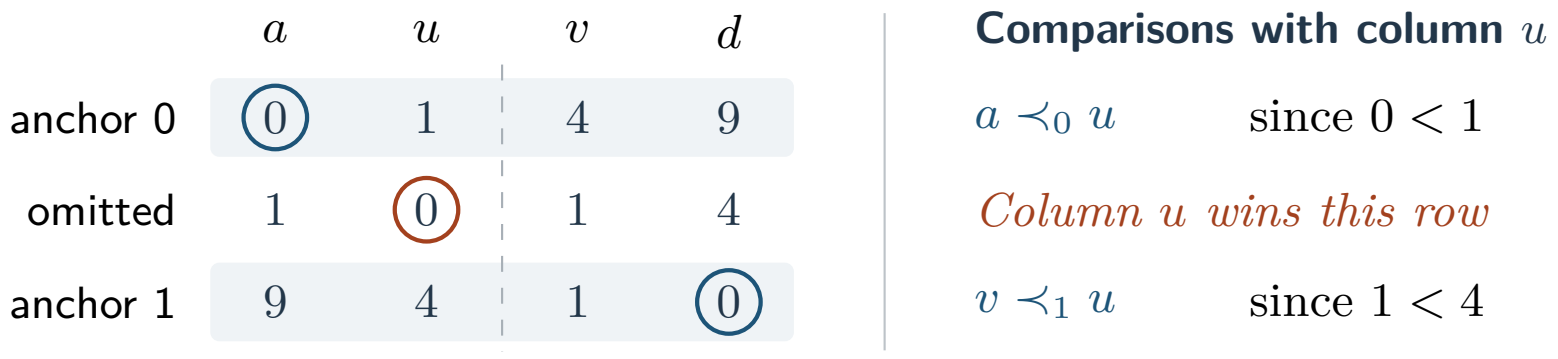

\myparagraph{Example on two rows}
Run \textsc{Reduce} on the two shaded rows of \cref{fig:four}.
We call these rows \emph{anchors} and number them locally as 0 and 1.
The unshaded row plays no role in this call.
\[
 \begin{array}{c|l|l}
  \text{Arrival}&\text{Comparisons in order}& \text{Stack after the arrival}\\ \hline
  a&\text{none}&[a]\\
  u&a\ltrow{0}u &[a,u]\\
  v&v\ltrow{1}u,\quad a\ltrow{0}v &[a,v]\\
  d&d\ltrow{1}v,\quad a\ltrow{0}d &[a,d]
 \end{array}
\]
When $v$ arrives, it beats $u$ on anchor 1 since $1<4$.
Column $u$ already lost to $a$ on anchor 0, so we can pop it.
The pop changes both the comparison partner and the row.
Now $v$ meets $a$ on anchor 0, where $a$ wins, so the scan pushes $v$.

\myparagraph{Recursion and interpolation}
Recurse on rows $1,3,5,\ldots$ and the surviving columns.
On each even row, scan the inclusive range between the winners of the two neighboring odd rows.
Use the first or last survivor for a missing boundary.
Monotonicity places the winner in this range.
In the example the recursion returns $d$ on anchor 1.
The scan on anchor 0 compares the two survivors $a,d$ and returns $a$.
A single row needs only a direct scan.

\myparagraph{Linear work and sequential dependence}
Each stack comparison pops a column or ends the comparisons for an arrival.
There are at most $c$ of each.
An interpolation range $[a,b]$ has width $(b-a)+1$.
Consecutive ranges share an endpoint, so the differences $b-a$ telescope to at most the number of survivors minus one.
Adding back one per even row gives $O(r)$ interpolation work.
The recursive call has $\lfloor r/2\rfloor$ rows and at most $r$ columns.
Thus the first call spends $O(r+c)$ work outside the recursion, and all subsequent costs sum to $O(r)$ by a geometric series.

Yet the scan can require $c-1$ successive comparisons.
If the entries on row 0 decrease strictly, each new column pops its predecessor and becomes the next comparison partner.
The stack never holds more than one column, but every arrival depends on the previous one.
\FloatBarrier

\subsection{Row sampling and interpolation}
\label{sec:anchors}

The interpolation step of \smawk{} extends to any regular spacing~\cite{tradeoff}.
For an $n$-row matrix with $c$ columns, fix a positive integer $h$ and choose the \emph{anchor rows}
\[
   \rows=(0,h,2h,\ldots,(R-1)h),\qquad R=\lceil n/h\rceil .
\]
On this submatrix, anchor index $i$ refers to row $ih$ of the input.
Let $z_i$ be its winner in the original column list.
The \emph{gap} after anchor $i$ consists of all rows strictly between that anchor and the next, or all remaining rows if $i=R-1$.
Set $z_R=c-1$ as a right boundary for the last gap.

By monotonicity, every winner in gap $i$ lies in $[z_i,z_{i+1}]$.
In particular, equal endpoints determine the entire gap.
Even counting empty gaps, the candidate widths sum to
\[
       \sum_{i=0}^{R-1}(z_{i+1}-z_i+1)
       = c-1-z_0+R \le c-1+R .
\]
Running \smawk{} on each nonempty gap and its column range therefore takes $O(n+c)$ total work.
A single gap can still span nearly all columns.
\Cref{sec:recovery} shows how to process such gaps in parallel.

During the anchor search we can discard any column that loses on all $R$ anchors.
For interpolation we must return to the original list.
In \cref{fig:four}, for example, column $u$ loses on both shaded rows but wins the row between them.

\subsection{Previous parallel algorithms}
\label{sec:prior}

Consider an $n\times n$ matrix with $R$ anchors.
On the submatrix of anchors and any $m$ selected columns, Atallah and Kosaraju~\cite{atallah} find all row winners in $O(\log n)$ time with $O(R+m)$ EREW PRAM processors~\cite[Lemma~2.6]{raman}.
Thus $R,m=O(n/L)$ suffice for linear work.
Spacing the anchors far enough apart controls $R$.
The challenge is to reduce $m$ from $n$ to $O(n/L)$ while preserving all anchor winners.

\myparagraph{Random sampling of columns}
Raman and Vishkin~\cite{raman} first solve the anchor problem on a random sample of columns.
To see how this helps, suppose we know a \emph{monotone chain}, one column $c_i$ per anchor $i$ with $c_0\le\cdots\le c_{R-1}$.
These columns need not be the true winners.
For $c_i<x<c_{i+1}$, discard column $x$ if
\[
       c_i\ltrow{i}x
       \qquad\text{and}\qquad
       c_{i+1}\ltrow{i+1}x .
\]
As in \textsc{Reduce}, the first comparison rules out $x$ on anchors $0,\ldots,i$ and the second on anchors $i+1,\ldots,R-1$.
For $x<c_0$ or $x>c_{R-1}$ only the comparison at the nearest end is needed.
Once the chain is known, all these tests are independent~\cite[Lemmas~3.1 and~3.2]{raman}.

Suppose we sample only $A$ and $D$ on the following two anchors.
\[
  \begin{array}{c|rrrrrr}
       & A & X & B & C & Y & D\\ \hline
    0  & 2 & 5 & 1 & 4 & 9 & 8\\
    1  & 8 & 9 & 4 & 1 & 5 & 2
  \end{array}
\]
The sample winners are $A$ and $D$.
Columns $X$ and $Y$ lose to $A$ on anchor 0 and to $D$ on anchor 1.
Column $B$ survives by beating $A$ on anchor 0, and $C$ survives by beating $D$ on anchor 1.
Thus both true winners survive even though the sample contains neither.

To count survivors, let $\rho_i$ be the rank of $c_i$ on anchor $i$ among all $n$ columns, with rank one best.
Every survivor either appears in the chain or beats some $c_i$ on anchor $i$.
There are at most $R$ chain columns and at most $\rho_i-1$ columns beating each $c_i$, giving at most $\sum_i\rho_i$ survivors.

Raman and Vishkin~\cite[Lemma~3.3 and Theorem~3.1]{raman} take $h=L^3$ and sample each column independently with probability $1/L$.
All anchors use the same sample, so their sample winners form a monotone chain.
Redraw if the sample is empty.
For $1\le t\le n$, rank greater than $t$ requires missing all $t$ best columns on that anchor.
A union bound on the first draw gives
\[
   \Pr\bigl[\text{some anchor misses all its top $t$ columns}\bigr]
       \le R(1-1/L)^t \le R e^{-t/L}.
\]
Taking $t$ a sufficiently large multiple of $L^2$ bounds the survivor count by $O(RL^2)=O(n/L)$ with high probability.
This argument needs no independence across anchors.

The sample itself has $O(n/L)$ columns with high probability by a Chernoff bound.
Thus both calls to Atallah and Kosaraju, first on the sample and then on the survivors, take $O(n)$ work and $O(\log n)$ time with high probability.
To avoid concurrent reads, the algorithm distributes copies of the bounding chain entries to the columns being tested.
Copying and compacting the survivors fit the same bounds.
The interpolation of Aggarwal and Park~\cite[Proposition~8]{tradeoff} also fits these bounds by filling in every $L^2$-th row, then every $L$-th row, then every row~\cite[Corollary~2.1]{raman}.
The algorithm is Las Vegas. A poor sample can increase the cost, but every deletion is safe.

\myparagraph{Simulating concurrent writes}
Raman and Vishkin's CRCW algorithm uses the same chain test with a different recursive search and processor allocation to achieve $O(\log\log n)$ time and $O(n)$ work with high probability~\cite[Section~3.3]{raman}.
To simulate a CRCW step in binary fork-join, collect the write requests of all $P$ processors and sort by destination, breaking ties by processor priority.
Only the first request for each destination writes.
This handles common, arbitrary, and priority writes.
The deterministic sort of Cole and Ramachandran~\cite{spms} costs $O(P\log(P+1))$ work and $O(\log(P+1)\log\log(P+2))$ span per step.
Over $T=O(\log\log n)$ steps with $PT=O(n)$, this generic simulation gives $O(n\log n)$ work and $O(\log n\,(\log\log n)^2)$ span with high probability.

\myparagraph{Deterministic matching of column pairs}
Bradford, Fleischer, and Smid~\cite[Sections~3.1--3.3]{bfs} take $h=\Theta(L)$.
In each round they partition the $m$ active columns into blocks of $w=\Theta(\sqrt{\log R})$ consecutive columns.
One processor per block eliminates some columns and groups others into disjoint \emph{yellow pairs}, leaving at most two unclassified columns per block.
Each pair receives an anchor index as its label, and the labels within a block are distinct.

A pair $(a,b)$ labeled $i$ has witnesses $a<c\le d<b$ satisfying
\[
                 c\ltrow{i}a
          \qquad\text{and}\qquad
                 d\ltrow{i}b .
\]
Thus $a$ loses on anchors $i,\ldots,R-1$ and $b$ loses on anchors $0,\ldots,i$.
Suppose a block to the right supplies a pair $(u,v)$ with the same label.
Now $b$ loses through $i$ and $u$ loses from $i$ onward.
Comparing them on anchor $i$ completes the argument for one of them~\cite[Lemma~14]{bfs}.
If $b\ltrow{i}u$, then $u$ also loses through $i$ and can be deleted.
Otherwise $b$ also loses from $i$ onward and can be deleted.

For example, suppose six columns in order have the following keys on anchor $i$.
\[
   \begin{array}{c|ccc|ccc}
       \text{Column}&a&c&b&u&e&v\\ \hline
       \text{Key}&6&1&3&5&2&7
   \end{array}
\]
Here $c$ witnesses both losses for $(a,b)$, and $e$ does the same for $(u,v)$.
Column $u$ loses to $e$ from $i$ onward.
Since $3<5$, it also loses to $b$ through $i$.
Thus we can delete $u$ without inspecting another row.

To produce labels, the local procedure uses up to $w$ binary search probes to bracket a change of order between two columns.
On each bounding row it deletes interior local maxima.
Such a column loses to its left neighbor on that row and above, and to its right neighbor on that row and below.
The remaining keys decrease to a minimum and then increase.
The procedures \textsc{ScanUp} and \textsc{ScanDown} pair columns on opposite sides of the minimum, testing successive rows to assign distinct labels or eliminate further columns~\cite[Figure~3 and Lemma~12]{bfs}.
Each iteration removes a column from local consideration, shrinks the row range by a factor of $2^w$ up to rounding, or reaches adjacent rows.
The $O(w+(\log R)/w)$ iterations take $O(\log R)$ work per block and $O(m\sqrt{\log R})$ work in total~\cite[Lemma~13]{bfs}.

A stable sort by label brings together pairs from different blocks in column order.
In a run of $q$ pairs, the $q-1$ comparisons between neighbors give $q-1$ disjoint deletions.
An interior pair contributes its left column to one comparison and its right column to the other.
The number of global deletions is therefore the number of yellow pairs minus the number of distinct labels.
Together with the local deletions this removes at least $m/4$ columns while $m\ge8R$ and $w\ge8$~\cite[Lemma~16]{bfs}.
Sorting up to $m/2$ pairs on a CREW PRAM costs $O(m\sqrt{\log m})$ work per round~\cite[Lemma~15]{bfs}.
The geometric decrease in $m$ gives $O(n\sqrt{\log n})$ total work.

Both local labeling and global sorting can therefore cost more than linear work.
Our basic algorithm computes just one label per block.
The next section shows how to obtain this label in linear work while retaining enough pairs to delete a constant fraction of the columns in two matching blocks.
\FloatBarrier

\section{Approximate Medians from Threshold Queries}
\label{sec:walk}

Fix a block of column pairs. Within each pair, the right column loses on a prefix of rows and the left column loses on the remaining suffix.
We seek a single boundary $s$ that certifies many losses on each side.
\Cref{sec:basic} combines two blocks with the same boundary to eliminate columns on all selected rows.
\Cref{sec:localchoice} uses the two sides of a single boundary separately.

\subsection{Column comparisons as threshold queries}
\label{sec:thresholds}

Number the $R$ selected rows in order from $0$ to $R-1$.
For columns $a<u$, define the \emph{threshold} $\tau(a,u)$ as the first row where $u$ beats $a$, or $R$ if there is no such row.
By \eqref{eq:tm},
\[
  a\ltrow{i}u \ \Longleftrightarrow\ i<\tau(a,u),
  \qquad
  u\ltrow{i}a \ \Longleftrightarrow\ i\ge\tau(a,u).
\]
Thus $\tau(a,u)$ also counts the rows where $a$ beats $u$.

Number the pairs within the block from $1$ to $b$ and write $\tau_j=\tau(a_j,u_j)$ for pair $j$.
A single comparison answers the \emph{threshold query}
\begin{equation}
      \test(j,i)=[\,\tau_j\le i\,]=[\,u_j\ltrow{i}a_j\,],
      \qquad 0\le i<R.
      \label{eq:oracle}
\end{equation}
The answer is always false for $i<0$ and always true for $i\ge R$.
We treat $\tau_1,\ldots,\tau_b$ as hidden integers in $[0,R]$ accessible only through $\test$.
Finding them separately by binary search could cost $\tightlog{R+1}$ comparisons per pair.

\myparagraph{The rank requirement}
An \emph{approximate median} is an integer $s\in[0,R]$ for which at least $b/8$ pairs satisfy $\tau_j\le s$ and at least $b/8$ satisfy $\tau_j\ge s$.
We also need a list of witnesses for each inequality.
A pair with $\tau_j=s$ can appear in both lists.

\begin{lemma}[Approximate median]\label{lem:sep}
Let $R\ge1$, $H\ge\tightlog{R+1}$, and $b=8H$.
A deterministic algorithm returns an approximate median $s$ and two lists $\Lo,\Hi$ of $H$ distinct pair indices each, in increasing order, such that
\[
       j\in\Lo\ \Longrightarrow\ \tau_j\le s,
       \qquad
       j\in\Hi\ \Longrightarrow\ \tau_j\ge s .
\]
It uses $O(1)$ queries per pair and $O(b)$ work, space, and span.
\end{lemma}

For a \emph{high pair} in $\Hi$, the right column loses on every row $i<s$.
For a \emph{low pair} in $\Lo$, the left column loses on every row $i\ge s$.
Either range may be empty.

\subsection{A binary tree walk with one step per pair}

All pairs share one binary search tree whose leaves are the $R+1$ possible thresholds.
The root represents $[0,R]$.
An internal node $[a,z]$ has children $[a,m]$ and $[m+1,z]$, where $m=\lfloor(a+z)/2\rfloor$.
The tree has height at most $H$.

Start at the root.
For each $j=1,\ldots,b$, count a visit to the current node, then move one edge toward the \emph{target} leaf $\tau_j$.
If already there, stay at that leaf.
The next pair starts from the resulting node and supplies its own target.

At $[a,z]$, move to the parent if $\test(j,a-1)$ or $\neg\test(j,z)$, since then $\tau_j\notin[a,z]$.
Otherwise stay at a leaf or use $\test(j,m)$ to choose a child.
This takes at most three comparisons per pair and adapts the backtracking rule of noisy binary search~\cite{frpu,karpkleinberg} to changing targets (\cref{sec:discussion}).

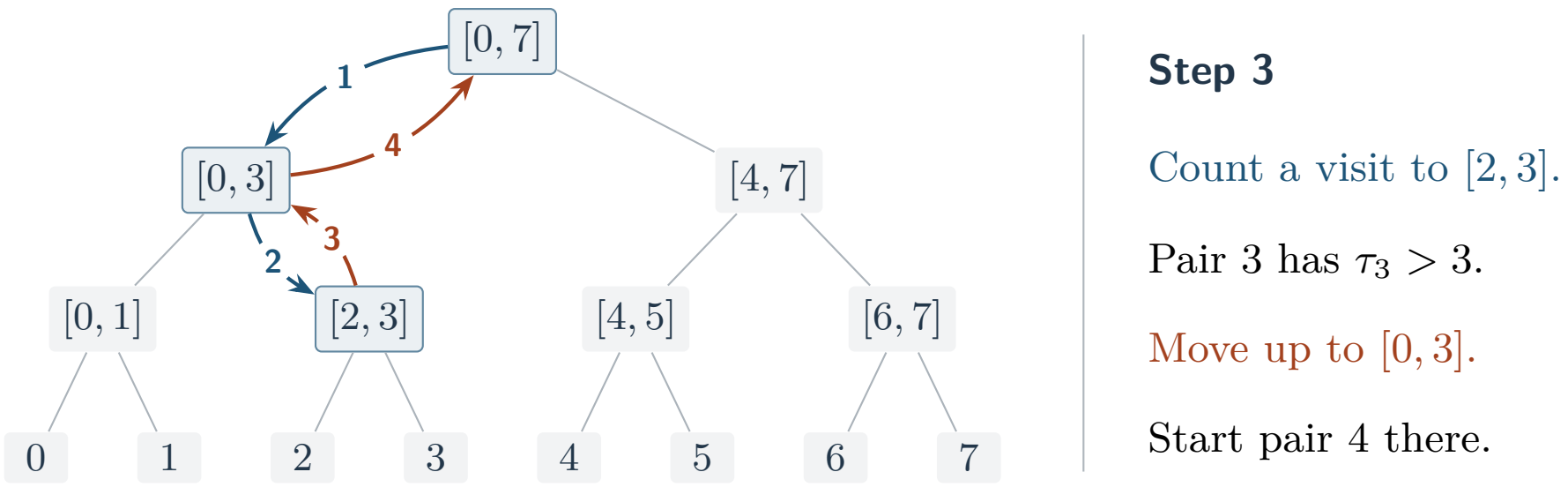
\begin{figure}[htb]
\centering
\begin{tikzpicture}[x=1cm,y=1.04cm,
    nd/.style={inner sep=2.7pt,font=\footnotesize,rounded corners=1.3pt,fill=ink!6,text=ink},
    visit/.style={fill=blueink!9,draw=blueink!70},
    back/.style={orangeink,-{Stealth[length=1.9mm]},line width=.8pt},
    down/.style={blueink,-{Stealth[length=1.9mm]},line width=.8pt},
    num/.style={circle,font=\scriptsize\sffamily\bfseries,inner sep=1.1pt,fill=white}]
  \node[nd,visit] (a) at (3.5,3) {$[0,7]$};
  \node[nd,visit] (b) at (1.5,2) {$[0,3]$};
  \node[nd] (c) at (5.5,2) {$[4,7]$};
  \node[nd] (d) at (.5,1) {$[0,1]$};
  \node[nd,visit] (e) at (2.5,1) {$[2,3]$};
  \node[nd] (f) at (4.5,1) {$[4,5]$};
  \node[nd] (g) at (6.5,1) {$[6,7]$};
  \foreach \j/\p in {0/d,1/d,2/e,3/e,4/f,5/f,6/g,7/g}{
    \node[nd,minimum width=4.8mm] (x\j) at (\j,0) {$\j$};
    \draw[ink!38] (\p)--(x\j);
  }
  \draw[ink!38] (d)--(b) (a)--(c)--(g) (c)--(f);
  \foreach \p/\q/\s/\t in {a/b/1/4,b/e/2/3}{
    \draw[down] (\p) to[bend right=22] node[num] {\s} (\q);
    \draw[back] (\q) to[bend right=22] node[num] {\t} (\p);
  }
  \draw[ink!36] (7.86,-.1)--(7.86,3.05);
  \node[anchor=west,text=ink,font=\small\sffamily\bfseries] at (8.22,2.77) {Step 3};
  \node[anchor=west,font=\small,text=blueink] at (8.22,2.07) {Count a visit to $[2,3]$.};
  \node[anchor=west,font=\small] at (8.22,1.42) {Pair 3 has $\tau_3>3$.};
  \node[anchor=west,font=\small,text=orangeink] at (8.22,.77) {Move up to $[0,3]$.};
  \node[anchor=west,font=\small] at (8.22,.12) {Start pair 4 there.};
\end{tikzpicture}

\medskip
\renewcommand{\arraystretch}{1.14}
\small
\begin{tabular*}{.98\linewidth}{@{\extracolsep{\fill}}crclcc@{}}
\toprule
Step $j$ & Hidden $\tau_j$ & Start & Queries and answers & Move & Next node\\
\midrule
1 & 2 & $[0,7]$ & $\le3$ yes & left & $[0,3]$\\
2 & 2 & $[0,3]$ & $\le3$ yes,\quad $\le1$ no & right & $[2,3]$\\
3 & 6 & \textcolor{blueink}{$[2,3]$} & $\le1$ no,\quad $\le3$ no & up & \textcolor{orangeink}{$[0,3]$}\\
4 & 6 & $[0,3]$ & $\le3$ no & up & $[0,7]$\\
\bottomrule
\end{tabular*}
\caption{The first four steps of the walk. Arrow $j$ starts at the node whose visit count increases on step $j$. Each test $\le i$ asks whether $\tau_j\le i$ by comparing pair $j$ on row $i$. We omit tests with answers implied by $0\le\tau_j\le7$.}
\label{fig:walk}
\end{figure}
\FloatBarrier

\myparagraph{Example}
In \cref{fig:walk}, $R=7$ and the first four thresholds are $2,2,6,6$.
Two steps reach $[2,3]$.
Pair 3 has $\tau_3>3$, so the walk moves up to $[0,3]$ even though this interval still excludes 6.
Pair 4 takes it back to the root.
Only starting positions count, giving one visit to $[0,7]$, two to $[0,3]$, and one to $[2,3]$.

\subsection{Selecting an approximate median from visit counts}
\label{sec:median-selection}

The walk may never reach a leaf.
Instead we seek a subtree containing at least $H$ targets, with each child omitting at least $2H$ of the $8H$ targets.
Let $V(v)$ be the number of steps that start in the subtree of $v$, including $v$ itself.
From the root, repeatedly descend to the leftmost child with at least $2H$ subtree visits.
Since the root's subtree accounts for all $8H$ steps, the stopping node $v$ satisfies
\[
      V(v)\ge 2H,\qquad V(u)<2H\quad\text{for every child $u$ of $v$}.
\]

Let $[a,z]$ be the interval of $v$.
We will show that at least $H$ thresholds lie in $[a,z]$.
Thus $a$ already has enough thresholds on its right, counting ties, and $z$ has enough on its left.
One scan can test the remaining inequalities.
Choose $s=a$ if at least $H$ thresholds satisfy $\tau_j\le a$.
Otherwise choose $s=z$ if at least $H$ satisfy $\tau_j\ge z$.
If both tests fail, choose the midpoint $\lfloor(a+z)/2\rfloor$.
Finally scan the pairs in order, testing $\test(j,s)$ for $\Lo$ and $\neg\test(j,s-1)$ for $\Hi$ (\cref{alg:walk}).

\myparagraph{Example of median selection}
Extend \cref{fig:walk} to $24$ pairs with $H=3$.
Repeat $(2,2,6,6)$ five times in total and append $(6,2,6,2)$.
The last four steps visit the right child twice, returning to the root each time.
\[
\begin{array}{l|rrrr}
 \text{Node }v &[0,7]&[0,3]&[2,3]&[4,7]\\ \hline
 \text{Steps starting at }v&7&10&5&2\\
 \text{Subtree visits } V(v)&24&15&5&2
\end{array}
\]
Descend to $[0,3]$ since $15\ge 2H=6$.
Its children have subtree counts 0 and 5, so we stop.
No threshold is at most 0, but twelve are at least 3.
Thus $s=3$, even though every threshold is 2 or 6.
The first three eligible indices on each side give $\Lo=(1,2,5)$ and $\Hi=(3,4,7)$.

\begin{algorithm}[htb]
\caption{\sepwalk{} on $b=8H$ pairs with thresholds in $[0,R]$}
\label{alg:walk}
$v\gets$ root of the implicit tree on $[0,R]$, with all counters initially zero\;
\For{$j\gets 1$ \KwTo $b$}{
  Count one visit to $v$ and let $[a,z]$ be its interval\;
  \uIf{$\test(j,a-1)$ or $\neg\test(j,z)$}{
    $v\gets$ parent of $v$\;
  }
  \ElseIf{$a<z$}{
    $m\gets\lfloor(a+z)/2\rfloor$\;
    \lIf{$\test(j,m)$}{$v\gets$ left child of $v$}
    \lElse{$v\gets$ right child of $v$}
  }
}
Sum visits in each subtree to obtain $V$, then reset $v$ to the root\;
\While{some child $u$ of $v$ has $V(u)\ge2H$}{
  $v\gets$ leftmost such child\;
}
$[a,z]\gets$ interval of $v$\;
\uIf{$a=z$ or at least $H$ indices satisfy $\test(j,a)$}{$s\gets a$\;}
\uElseIf{at least $H$ indices satisfy $\neg\test(j,z-1)$}{$s\gets z$\;}
\Else{$s\gets\lfloor(a+z)/2\rfloor$\;}
$\Lo\gets$ first $H$ indices satisfying $\test(j,s)$\;
$\Hi\gets$ first $H$ indices satisfying $\neg\test(j,s-1)$\;
\Return $(s,\Lo,\Hi)$\;
\end{algorithm}

\FloatBarrier
\subsection{Correctness and complexity}

\begin{proof}[Proof of \cref{lem:sep}]
Count repeated targets separately, once for each pair.
We translate the stopping conditions on visits into two bounds on targets.

\myparagraph{At least $H$ targets lie in $[a,z]$}
Let $x$ count these targets.
Of the $V(v)$ steps starting in the subtree of $v$, at most $x$ have targets inside it.
Each remaining step goes up an edge toward a target outside.
Match that step with the most recent descent along the same edge.
These descents exist and are distinct because the walk starts at the root and must cross the edge downwards between any two upward crossings.
Each matched descent had a target in the subtree, even if it entered $v$ from its parent.
There are at most $x$ such descents, so $2H\le V(v)\le 2x$.

\myparagraph{At least $2H$ targets lie outside each child's interval}
Suppose fewer than $2H$ targets lie outside the subtree of a child $u$.
More than $6H$ steps then target its subtree.
Since $V(u)<2H$, more than $4H$ of those steps start outside it.
Each reduces the distance to the subtree by one.
That distance starts at most $H$ and increases only on steps targeting leaves outside, by at most one per step.
Its final value would be less than $H+2H-4H<0$.

\myparagraph{Rank guarantees}
The first bound justifies the endpoint tests and settles the case of a leaf.
If both tests fail, write $m=\lfloor(a+z)/2\rfloor$.
At least $2H$ targets lie outside the right child's interval $[m+1,z]$.
The failed test at $z$ leaves fewer than $H$ above $z$, so at least $H$ are at most $m$.
Likewise, at least $2H$ targets lie outside the left child's interval $[a,m]$, and fewer than $H$ lie below $a$.
Thus at least $H$ exceed $m$.
In all cases the final scan can fill both lists.

\myparagraph{Cost}
Create nodes on first arrival, storing the interval, parent, children, and visit count.
At most $b+1$ nodes are needed.
Process the nodes in reverse creation order, adding each nonroot counter to its parent's counter. This gives $V$ at every node, with zero for missing children.
The second descent takes at most $H$ steps.
Each pair uses at most three queries in the walk, two for the endpoint tests, and two for the lists.
All steps together take $O(b)$ work, space, and span.
\end{proof}

\subsection{Round lower bound for threshold queries}
\label{sec:oraclelower}

In one round we may issue any number of queries in parallel, choosing them all before seeing their answers.
For $H=\tightlog{R+1}$ the walk uses $O(\log(R+1))$ rounds.
We show that this is optimal up to a constant factor under a linear query budget.

\begin{proposition}[Round lower bound]\label{prop:oracle}
For $b\ge1$ and fixed $C>0$, any deterministic algorithm that finds an approximate median of $b$ hidden integers in $[0,R]$ with at most $Cb$ individual threshold queries needs $\Omega(\log(R+1))$ rounds in the worst case.
\end{proposition}

\begin{proof}
Initially all $b$ thresholds are free to take any value in $I=[0,R]$.
As we answer queries, we shrink $I$ and fix some thresholds, keeping more than $7b/8$ free to take any common value in $I$.

Fix an integer $p>\max\{8C,1\}$.
While $|I|\ge2p$, divide $I$ into $p$ nearly equal consecutive parts at the start of each round.
A query $\test(j,i)$ about a free threshold can distinguish values in at most one part, the one containing both $i$ and $i+1$.
Thus, in a round of $k$ queries, some part $J$ has at most $k/p$ such queries.
Fix the thresholds addressed by those queries to arbitrary values in $J$.
Answer all queries about fixed thresholds directly.
The remaining queries have constant answers throughout $J$, so we give those answers and set $I=J$.

The total number of fixed thresholds is at most $Cb/p<b/8$.
For any $x\in I$, setting all free thresholds to $x$ forces $s=x$, since fewer than $b/8$ values can lie strictly on either side.
Thus the algorithm cannot stop while two values remain possible.
Each round retains at least $\lfloor |I|/p\rfloor\ge |I|/(2p)$ values until $|I|<2p$.
Reaching that point takes $\Omega(\log(R+1))$ rounds.
\end{proof}

This lower bound applies to individual threshold queries. Matrix search also allows comparisons across pairs.
\Cref{sec:basic} runs many walks in parallel on the same anchors.
In \cref{sec:precision}, sampling fewer rows reduces the threshold domain and shortens each walk.
\FloatBarrier

\section{A Linear-Work Algorithm with \texorpdfstring{$O(\log^2 N)$}{O(log² N)} Span}
\label{sec:basic}

To prove \cref{thm:basic}, write $n=r$ for the row count and set $L=\tightlog{n+1}$.
First suppose $c\le n$.
We choose $R=\lceil n/h\rceil$ anchors at spacing $h$ as in \cref{sec:anchors}.
We will search the anchors by middle-row recursion, then interpolate on the original columns.
The recursion fits our linear work budget if its two dimensions are both $O(n/L)$.

Choosing $h$ controls the row count $R$.
To reduce the width, we can discard any column that loses on every anchor.
In each round we group the active columns into pairs and use approximate medians to find many independent deletions.
The width at which the reduction stops will determine our choice $h=L^2$.

\subsection{Column elimination by threshold inversions}
\label{sec:matching}

During the reduction, $\tau$ and $\ltrow{i}$ refer to the $R$ anchors.
Thus a comparison on anchor $i$ accesses row $ih$ of the matrix.

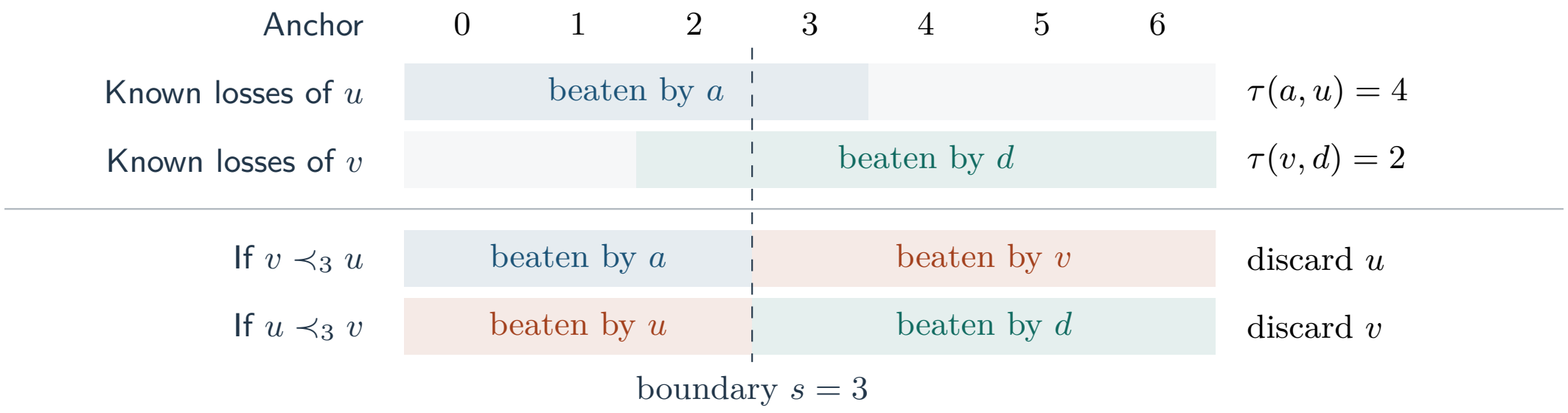
\begin{figure}[htb]
\centering
\begin{tikzpicture}[x=1.04cm,y=.61cm,font=\small]
  \foreach \i in {0,...,6} {
    \node[font=\footnotesize] at (\i+.5,0) {$\i$};
  }
  \node[anchor=east,font=\footnotesize\sffamily,text=ink] at (-.23,0) {Anchor};
  \foreach \y/\lab in {-1/{Known losses of $u$},-2/{Known losses of $v$},-3.45/{If $v\ltrow{3}u$},-4.45/{If $u\ltrow{3}v$}}{
    \node[anchor=east,font=\footnotesize\sffamily,text=ink] at (-.23,\y) {\lab};
    \fill[ink!4] (0,\y-.415) rectangle (7,\y+.415);
  }
  \foreach \y/\a/\z/\lab/\colorname in {
     -1/0/4/a/blueink,-2/2/7/d/tealink,
     -3.45/0/3/a/blueink,-3.45/3/7/v/orangeink,
     -4.45/0/3/u/orangeink,-4.45/3/7/d/tealink}{
    \fill[\colorname!11] (\a,\y-.415) rectangle (\z,\y+.415);
    \node[text=\colorname,font=\footnotesize] at ({(\a+\z)/2},\y) {beaten by $\lab$};
  }
  \node[anchor=west,font=\footnotesize] at (7.15,-1) {$\tau(a,u)=4$};
  \node[anchor=west,font=\footnotesize] at (7.15,-2) {$\tau(v,d)=2$};
  \node[anchor=west,font=\footnotesize] at (7.15,-3.45) {discard $u$};
  \node[anchor=west,font=\footnotesize] at (7.15,-4.45) {discard $v$};
  \draw[ink!38] (-3.45,-2.72)--(10,-2.72);
  \draw[ink,dashed] (3,-.35)--(3,-4.97);
  \node[below,text=ink,font=\footnotesize] at (3,-4.97) {boundary $s=3$};
\end{tikzpicture}
\caption{The two upper bars show where $u$ loses to $a$ and $v$ loses to $d$. For $s=3$ we use only the first three anchors of the upper bar and the last four of the second. The lower bars show who beats the discarded column on each anchor for either outcome of the comparison on anchor 3.}
\label{fig:losses}
\end{figure}

Take two pairs $(a,u)$ and $(v,d)$ with $a<u<v<d$.
Column $u$ loses to $a$ on the prefix $i<\tau(a,u)$, and $v$ loses to $d$ on the suffix $i\ge\tau(v,d)$.
These ranges cover all the anchors precisely when the thresholds form a \emph{weak inversion}, meaning that some integer $s$ satisfies
\begin{equation}
                 \tau(a,u)\ \ge\ s\ \ge\ \tau(v,d).
                 \label{eq:inversion}
\end{equation}
Under \eqref{eq:inversion}, at least one of $u,v$ loses \emph{to an outer column} on each anchor.
One more comparison suffices to identify a \emph{single} inner column that loses on all anchors.
For instance, thresholds 4 and 2 allow any $s\in\{2,3,4\}$.
\Cref{fig:losses} illustrates $s=3$.

\FloatBarrier

\begin{lemma}[Four columns]\label{lem:four}
For $a<u<v<d$, given any integer $s$ satisfying \eqref{eq:inversion}, at most one more comparison identifies a column in $\{u,v\}$ that wins no anchor row.
\end{lemma}
\begin{proof}
If $s=R$, then $u$ loses to $a$ on every anchor.
Otherwise compare $u$ and $v$ on anchor $s$ and apply \eqref{eq:tm}.
\begin{itemize}
\item If $v\ltrow{s}u$, then $v$ beats $u$ on every anchor $i\ge s$.
On each $i<s$, column $a$ beats $u$.
Discard $u$.
\item If $u\ltrow{s}v$, then $u$ beats $v$ on every anchor $i<s$.
On each $i\ge s$, column $d$ beats $v$.
Discard $v$.
\end{itemize}
This also works at $s=0$, when the prefix is empty and we could discard $v$ immediately.
\end{proof}

\myparagraph{Comparison with the SMAWK scan}
In \cref{fig:four}, comparing $a$ with $u$ on anchor 0 and $v$ with $d$ on anchor 1 gives $\tau(a,u)\ge1\ge\tau(v,d)$.
These comparisons can run in parallel.
On anchor 1, column $v$ then beats $u$ by $1<4$, so we discard $u$ just as in the stack scan.
As in the yellow-pair rule of Bradford et al.~\cite[Lemma~14]{bfs}, the inner comparison uses only one bound per pair.

\myparagraph{Increasing thresholds}
If $\tau(a,u)<\tau(v,d)$, the two losing ranges leave a gap, and both inner columns can win.
For example, let the two rows on $a,u,v,d$ be $(1,0,1,4)$ and $(4,1,0,1)$.
These are squared distances from positions 1 and 2 to positions $0,1,2,3$, so the matrix is totally monotone.
The thresholds are 0 and 2, and $u$ and $v$ each win a row.

\FloatBarrier
\subsection{Matching blocks by approximate medians}
\label{sec:exact}

We now need many disjoint weak inversions.
Pair the $m$ active columns from left to right, leaving the last column unpaired if $m$ is odd.
Even though the row winners are monotone, the $P=\lfloor m/2\rfloor$ thresholds can occur in any order.
For example, on $2P$ columns we can realize arbitrary thresholds $t_k\in[0,R]$ for $0\le k<P$ by setting the entries on anchor $i$ to
\begin{equation}
 M(ih,2k)=3k,\qquad
 M(ih,2k+1)=
 \begin{cases}
  3k+1 & i<t_k,\\
  3k-1 & i\ge t_k .
 \end{cases}
 \label{eq:independent}
\end{equation}
Within pair $k$ the left column wins exactly the first $t_k$ anchors.
Across pairs, every column of the earlier pair always wins.
This gives total monotonicity on the anchors, and we can fill each gap with copies of the preceding anchor.

\myparagraph{Matching individual pairs}
Suppose all pair thresholds are known.
Sort the pairs by threshold, breaking ties by column order.
Within each run of equal thresholds, match the first pair with the second, the third with the fourth, and so on.
Each match satisfies \eqref{eq:inversion} with equality and gives one deletion by \cref{lem:four}.
At most one pair per threshold remains unmatched.
Since there are $R+1$ possible thresholds, for $P\ge2(R+1)$ we get at least
\[
                 \frac{P-(R+1)}{2}\ \ge\ \frac P4
\]
independent deletions.
Repeating this procedure with fresh pairs would reduce the width to $O(R)$.

Two steps in this approach can exceed the linear work budget for a round.
\[
\begin{array}{l|l}
 \text{Find each threshold by binary search} & O(P\log(R+1))\\
 \text{Group equal thresholds by comparison sorting} & O(P\log(P+1))
\end{array}
\]
Both costs come from handling one key per pair.
We can afford a logarithmic cost per key if each key represents a logarithmic number of pairs.

\myparagraph{One label per block}
Group the pairs into blocks of $b$ consecutive pairs, setting aside any incomplete block.
For $b=\Theta(L)$, sorting one record per full block costs $O((m/b)L)=O(m)$ work since $m\le n$.
A single representative pair per block, however, gives only one deletion per match.
To remove a constant fraction of the columns, we need $\Omega(b)$ deletions per match.

\begin{figure}[htb]
\centering
\begin{tikzpicture}[x=1.1cm,y=.8cm,font=\small,
  cell/.style={fill=ink!5,rounded corners=1.5pt,minimum width=.86cm,minimum height=.62cm},
  high/.style={cell,draw=blueink!65,fill=blueink!10,text=blueink},
  low/.style={cell,draw=tealink!65,fill=tealink!10,text=tealink}]
  \foreach \i in {1,2,3}{
    \node[cell] at (\i-1,.74) {$\i$};
    \node[high] (l\i) at (\i+2,.74) {$\the\numexpr\i+3\relax$};
    \node[low] (r\i) at (\i+2,-.74) {$\i$};
    \node[cell] at (\i+5,-.74) {$\the\numexpr\i+3\relax$};
    \draw[-{Stealth[length=1.5mm]},ink,line width=.6pt] (l\i.south)--(r\i.north);
  }
  \node[anchor=east,font=\small\sffamily,text=ink] at (-.57,.74) {Earlier block};
  \node[anchor=east,font=\small\sffamily,text=ink] at (-.57,-.74) {Later block};
  \node[anchor=west,text=blueink] at (5.55,.74) {take $\tau\ge 3$};
  \node[anchor=east,text=tealink] at (2.45,-.74) {take $\tau\le 3$};
\end{tikzpicture}
\caption{A schematic match at $s=3$. Each box shows a threshold. Within each block the thresholds increase, but matching the highlighted pairs in list order gives three weak inversions across blocks.}
\label{fig:match}
\end{figure}
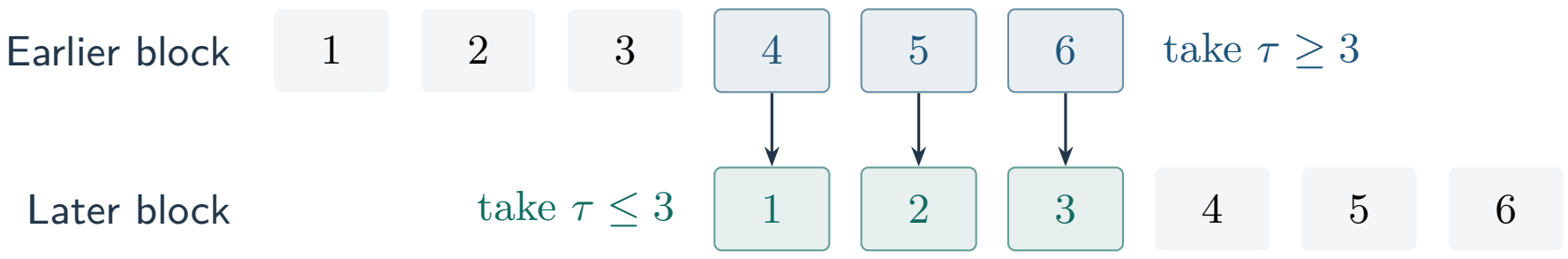

Set $H=\tightlog{R+1}$ and $b=8H$.
For each full block, \cref{lem:sep} computes an approximate median $s$ and lists $\Lo,\Hi$ in $O(b)$ work.
Use $s$ as the block's \emph{label}.
If two blocks have the same label, take the $H$ high pairs from the \emph{earlier} block and the $H$ low pairs from the \emph{later} block.
Every high pair $(a,u)$ and low pair $(v,d)$ so chosen satisfy
\[
         a<u<v<d,\qquad \tau(a,u)\ge s\ge\tau(v,d).
\]
Any bijection between the lists gives $H=b/8$ disjoint applications of \cref{lem:four}.
As \cref{fig:match} illustrates, this works even if neither block contains an inversion.
The lists within a block may overlap, since we use only one list per block.

Match blocks with equal labels in column order, just as we matched individual pairs.
At most $R+1$ full blocks remain unmatched.
If $m\ge4b(R+1)$, we have at least $2(R+1)$ full blocks, so at least half of them participate.
Thus using blocks raises the stopping width from $O(R)$ to $O(bR)$.
\FloatBarrier

\subsection{Parallel column reduction on the anchor rows}
\label{sec:blocks}

\Cref{alg:prune} starts with the anchor list $\rows$ and an ordered array $\cols$ of all $c$ columns.
Throughout the reduction, $R=|\rows|$, $H=\tightlog{R+1}$ and $b=8H$ stay fixed.
Only the active array $\cols$ and its length $m$ change.

\myparagraph{One round of reduction}
Form $F=\lfloor m/(2b)\rfloor$ full blocks of $2b$ columns.
In parallel for each full block $p$, run \sepwalk{} on its $b$ disjoint consecutive pairs.
Keep its label $s_p$ and the lists $\Lo_p,\Hi_p$.
In \cref{alg:prune}, $\Hi_p[j]$ and $\Lo_p[j]$ denote the column pairs identified by the $j$th indices in these lists. Each pair stores its two positions in $\cols$.

Sort the records $(s_p,p)$ lexicographically, leaving the lists in place.
Within each equal-label run, match the first block with the second, the third with the fourth, and so on.
For each match $p<q$, pair the $j$th entry of $\Hi_p$ with the $j$th entry of $\Lo_q$ for $1\le j\le H$.
Apply \cref{lem:four} to all these quadruples in parallel.
Compact the survivors in column order, including every column in the short tail.
The next round forms fresh pairs from this compacted array.

\myparagraph{Example of a block match}
Take $R=7$, so $H=3$ and each block has $24$ pairs.
Let the first two blocks both use the threshold sequence of \cref{sec:median-selection}.
They receive the same label $s=3$.
The earlier block supplies $\Hi=(3,4,7)$ and the later block $\Lo=(1,2,5)$.

Number pairs within a block from 1 as in \cref{alg:walk}.
The two blocks occupy columns $0,\ldots,47$ and $48,\ldots,95$.
Thus pair 3 of the first block is $(4,5)$ and pair 1 of the second is $(48,49)$.
Column 5 loses before anchor 3 and column 48 loses from anchor 3 onward.
It remains to compare columns 5 and 48 on anchor 3.

For concreteness take the entries from \eqref{eq:independent}, where $k$ numbers pairs across all blocks from zero.
Every column in an earlier pair beats every column in a later pair, so each comparison discards $v$.
\[
  \begin{array}{cc|cc|c|c}
    \text{Pair in }\Hi&\text{Pair in }\Lo&(a,u)&(v,d)&
       \text{Compare on anchor 3}&\text{Discard}\\ \hline
    3&1&(4,5)&(48,49)& 7<72  &48\\
    4&2&(6,7)&(50,51)& 10<75 &50\\
    7&5&(12,13)&(56,57)&19<84&56
  \end{array}
\]
On other inputs the outcome may differ from one quadruple to the next.
The guarantees $\tau(a,u)\ge3$ and $\tau(v,d)\le3$ suffice in every case.

\myparagraph{Stopping condition}
Seven anchors give eight possible labels.
Among 16 full blocks, at least eight must participate, giving at least four matches and 12 deletions.
If all 16 repeat our example, eight matches remove 24 of the $16\cdot48=768$ columns.
The remaining 744 columns form only 15 full blocks, so the algorithm stops.

\begin{algorithm}[htb]
\caption{\prune$(\rows,\cols)$ on the $R$ anchors in $\rows$}
\label{alg:prune}
$H\gets\tightlog{R+1}$, \quad $b\gets 8H$\;
\While{$|\cols|\ge 4b(R+1)$}{
  Mark every position of $\cols$ as live\;
  \ParFor{each full block $p$ of $2b$ consecutive positions in $\cols$}{
    $(s_p,\Lo_p,\Hi_p)\gets\sepwalk$ on the $b$ disjoint pairs of $p$ over $\rows$\;
  }
  Sort the records $(s_p,p)$ and match disjoint consecutive blocks in each equal-label run\;
  \ParFor{each match $(p,q)$ with $p<q$ and each $j\in\{1,\ldots,H\}$}{
    $s\gets s_p$, \quad $(a,u)\gets \Hi_p[j]$, \quad $(v,d)\gets \Lo_q[j]$\;
    \lIf{$s=R$}{mark $u$ for deletion}
    \lElseIf{$v\ltrow{s}u$ on the anchors}{mark $u$ for deletion}
    \lElse{mark $v$ for deletion}
  }
  $\cols\gets$ stable compaction of the live positions of $\cols$\;
}
\Return $\cols$\;
\end{algorithm}

\begin{lemma}[Deletions per round]\label{lem:progress}
When $m\ge4b(R+1)$, one round of \cref{alg:prune} preserves every anchor winner and eliminates at least $m/128$ columns.
\end{lemma}
\begin{proof}
The two lists used by a match belong to different blocks, and the pairs in each list are disjoint.
Since no block is matched twice, all quadruples are disjoint.
Each quadruple loses one column by \cref{lem:four}.
That column loses on every anchor to a member of the same quadruple, so all anchor winners survive.

There are $F\ge 2(R+1)$ full blocks.
At most $R+1$ remain unmatched, so we obtain at least $F/4$ matches.
Each eliminates $H=b/8$ columns.
Using $F=\lfloor m/(2b)\rfloor\ge m/(4b)$ gives at least $(F/4)(b/8)\ge m/128$ deletions.
\end{proof}

\FloatBarrier
\myparagraph{Computing the matches in parallel}
We use the deterministic SPMS sort of Cole and Ramachandran~\cite{spms}.
It sorts $F$ records in $O(F\log F)$ work and $O(\log F\log\log F)$ span with binary forks and joins.
Only the label and the block index move.
These keys are distinct, so the sort need not be stable.

Number the sorted positions from zero.
Place the position of each run start in an auxiliary array, with zero elsewhere.
A prefix maximum gives every position the start of its run.
Subtracting this start gives the record's rank within the run.
An even rank starts a match if the next record exists and has the same label.
Since the quadruples are disjoint, each deletion writes to a distinct position.

\myparagraph{Choosing the anchor spacing}
Let $m'$ be the number of surviving columns.
The middle-row search costs $O(m'\log(R+1)+R)$ work, as shown in \cref{sec:recovery}.
For polylogarithmic spacing $h$ we have $R=\lceil n/h\rceil$ and $b=\Theta(L)$.
The stopping rule gives $m'<4b(R+1)=O(RL)$.
If $h=L$, this bounds $m'$ only by $O(n)$, and the search could still cost $O(nL)$ work.
We therefore take $h=L^2$, giving
\[
   \underbrace{R=O(n/L^2)}_{\text{anchors}}
    \quad\Longrightarrow\quad
   \underbrace{m'=O(n/L)}_{\text{surviving columns}}
    \quad\Longrightarrow\quad
   \underbrace{O(m'\log(R+1)+R)=O(n)}_{\text{middle-row search}} .
\]
One factor of $L$ pays for grouping the pairs and the other for the levels of the search.

\begin{lemma}[Cost of reduction]\label{lem:prune}
Suppose a matrix has $n$ rows and at most $n$ columns.
Choose anchors at spacing $h=L^2$ starting at row $0$.
Then \prune{} leaves $O(n/L)$ columns, including all anchor winners, in $O(n)$ work and $O(L(\log L)^2)$ span.
\end{lemma}
\begin{proof}
Here $R=\lceil n/L^2\rceil$, so $\log(R+1)=\log n-2\log L+O(1)=\Theta(L)$ as $n$ grows.
Thus $b=\Theta(L)$ and the stopping threshold $4b(R+1)$ is $\Theta(n/L)$.
If the initial width is smaller, \prune{} returns immediately.
Otherwise \cref{lem:progress} preserves the anchor winners and bounds the width after $j$ rounds by $n(127/128)^j$.
Thus $O(\log L)$ rounds suffice to bring the width below the threshold.

In a round with $m$ active columns, the walks and list construction cost $O(Fb)=O(m)$ work and $O(b+\log F)$ span by \cref{lem:sep}, including forks and joins.
Since $F\le m/(2b)$ and $\log F\le L$, sorting costs
\[
             O(F\log F)=O\bigl((m/b)L\bigr)=O(m)
\]
work and $O(L\log L)$ span.
The scans, comparisons, and compaction cost $O(m)$ work and $O(L)$ span.
Summing the work over geometrically decreasing widths and charging the full sorting span for each round gives
\[
  O\!\left(n\sum_{j\ge0}(127/128)^j\right)=O(n),
  \qquad
  O\!\left(\underbrace{\log L}_{\text{rounds}}\,
           \underbrace{L\log L}_{\text{span per round}}\right)
      = O(L(\log L)^2). \qedhere
\]
\end{proof}
\FloatBarrier

\subsection{Finding the anchor minima and interpolating the remaining rows}
\label{sec:recovery}

The reduced list $\cols'$ still contains every anchor winner.
We now determine which column wins each anchor by searching $\cols'$.
For interpolation we return to the original list $\cols$, since a discarded column can win between anchors as in \cref{fig:four}.

For a wide input, \cref{alg:basic} first splits $\cols$ into slabs of width at most $n$.
All slabs share the same rows.
A slab is specified by two positions in $\cols$ and writes its answers to a private array.
We reduce these answers independently for each row, using the same tie rule as in the original matrix.

\begin{algorithm}[htb]
\caption{Basic search on $n$ rows and an ordered list $\cols$ of $c$ columns}
\label{alg:basic}
\If{$c>n$}{
  Split $\cols$ into $\lceil c/n\rceil$ consecutive slabs of width at most $n$\;
  \ParFor{each slab}{Run basic search on the $n$ rows and this slab\;}
  \Return each row's winner by parallel reduction over its slab winners\;
}
$L\gets\tightlog{n+1}$,\quad $h\gets L^2$,\quad $R\gets\lceil n/h\rceil$\;
$\rows\gets (0,h,\ldots,(R-1)h)$\;
$\cols'\gets\prune(\rows,\cols)$ using \cref{alg:prune}, retaining $\cols$\;
Find the winners of $\submat{\rows}{\cols'}$ by middle-row recursion\;
Translate these winners to positions $z_0,\ldots,z_{R-1}$ in $\cols$ and set $z_R\gets c-1$\;
\ParFor{each nonempty gap of $g$ rows following anchor $i$}{
  Split $\cols[z_i,\ldots,z_{i+1}]$ into consecutive slabs of width at most $g$\;
  \ParFor{each slab}{
    Find its winners on the $g$ rows by sequential \smawk{}\;
  }
  Reduce the slab winners independently for each of the $g$ rows\;
}
\Return the winners of all rows in row order\;
\end{algorithm}
\FloatBarrier

\myparagraph{Search on the reduced matrix}
Assume $c\le n$ and write $m'=|\cols'|$.
Each recursive call takes a consecutive interval of anchor indices and a consecutive range of positions in $\cols'$.
If the interval is empty, return.
Otherwise find the winner of its middle anchor by a parallel minimum reduction over the range.
By monotonicity, the earlier anchors need only the positions up to this winner and the later anchors need only the positions from this winner onward.
Recurse on the two sides in parallel.
By \cref{lem:prune}, every winner found this way is also correct on the original columns.

For example, if the middle anchor's winner is at position 3 in the range $[0,9]$, the child ranges are $[0,3]$ and $[3,9]$.
Both include position 3 because the same column can win on several rows.
Their widths sum to 11, just one more than the parent's width.

Each split duplicates at most one position, and at most $2^d-1$ splits precede depth $d$.
Thus the total width at this depth is at most $m'+2^d-1$.
Each child has at most half as many rows as its parent, giving at most $\lfloor\log R\rfloor+1$ levels.
By \cref{lem:prune}, the work is
\[
        O\!\left(\sum_{d=0}^{\lfloor\log R\rfloor}(m'+2^d)\right)
         =O\bigl(m'\log(R+1)+R\bigr)=O(n).
\]
A dependency path visits at most one call per level, each with $O(L)$ span, giving $O(L^2)$ span.
During compaction we retain each surviving column's position in $\cols$, so translating the winners takes constant work per anchor.

\myparagraph{Interpolation between anchors}
Let $z_i$ be the winning position of anchor $i$ in $\cols$ and append $z_R=c-1$ for the final gap.
The first anchor is row zero.
In each nonempty gap following anchor $i$, search positions $[z_i,z_{i+1}]$.
Writing $g$ for the gap's row count and $w=z_{i+1}-z_i+1$ for its width, we obtain
\begin{equation}
        \sum_{\rm gaps} g\le n,\qquad
        \sum_{\rm gaps}(w-1)\le c-1 .
        \label{eq:telescoping}
\end{equation}
Indeed, the gaps are disjoint and the successive differences telescope to $c-1-z_0$ when we include even the empty gaps.

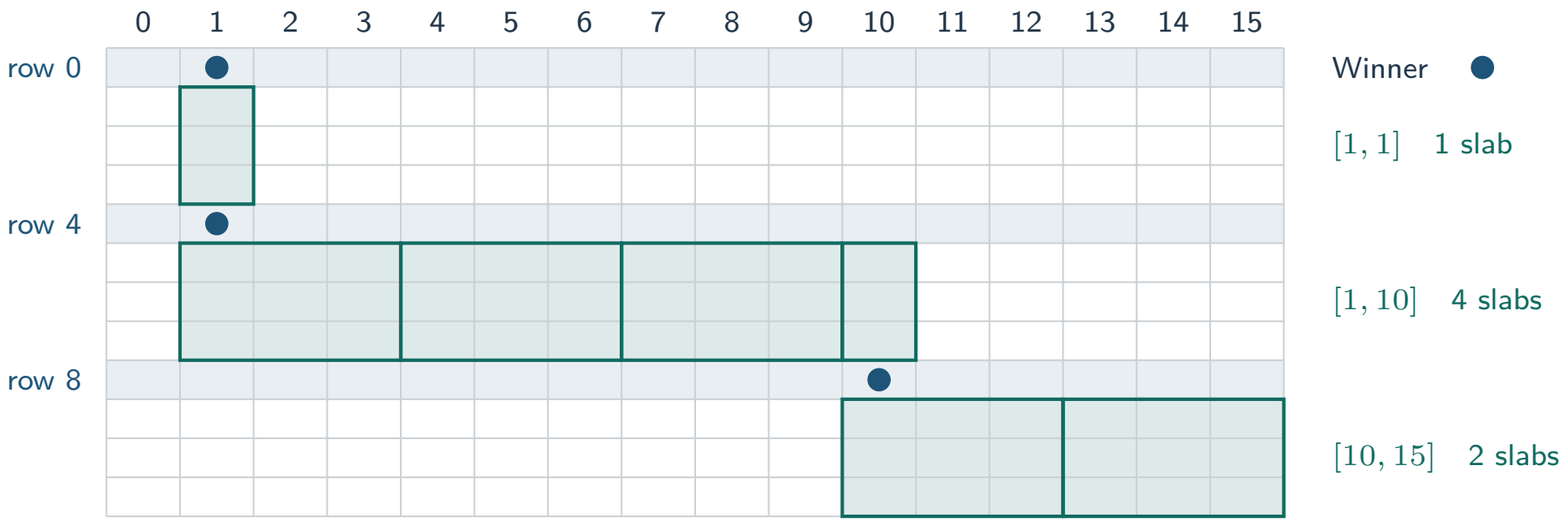
\begin{figure}[htb]
\centering
\begin{tikzpicture}[x=.60cm,y=-.318cm,font=\scriptsize\sffamily]
  \foreach \y in {0,4,8} {
    \fill[blueink!10] (0,\y) rectangle (16,\y+1);
    \node[anchor=east,text=blueink] at (-.13,\y+.5) {row \y};
  }
  \foreach \x/\y/\w in {1/1/1,1/5/3,4/5/3,7/5/3,10/5/1,10/9/3,13/9/3}{
    \fill[tealink!14] (\x,\y) rectangle (\x+\w,\y+3);
  }
  \draw[ink!23,thin] (0,0) grid[xstep=.60cm,ystep=.318cm] (16,12);
  \foreach \x/\y/\w in {1/1/1,1/5/3,4/5/3,7/5/3,10/5/1,10/9/3,13/9/3}{
    \draw[tealink,line width=.8pt] (\x,\y) rectangle (\x+\w,\y+3);
  }
  \foreach \x/\y in {1/0,1/4,10/8}{
    \fill[blueink] (\x+.5,\y+.5) circle[radius=2.7pt];
  }
  \foreach \x in {0,...,15}{\node[ink] at (\x+.5,-.68) {\x};}
  \node[anchor=west,text=ink] at (16.45,0.5) {Winner};
  \fill[blueink] (18.7,.5) circle[radius=2.7pt];
  \node[anchor=west,text=tealink] at (16.45,2.5) {$[1,1]$\quad 1 slab};
  \node[anchor=west,text=tealink] at (16.45,6.5) {$[1,10]$\quad 4 slabs};
  \node[anchor=west,text=tealink] at (16.45,10.5) {$[10,15]$\quad 2 slabs};
\end{tikzpicture}
\caption{Interpolation on 12 rows and 16 columns with spacing four, chosen for illustration. Dots mark the anchor winners. Each outlined slab covers all three rows of its gap and at most three candidate columns. In the second gap, four slabs cover all ten candidates.}
\label{fig:gaps}
\end{figure}

In \cref{fig:gaps} the winners on rows $0,4,8$ are $1,1,10$.
Rows 1 through 3 all have winner 1.
Rows 5 through 7 can use columns 1 through 10, including any pruned columns.
Rows 9 through 11 use columns 10 through 15.
The widths sum to $1+10+6=17$, and their contributions to the second sum in \eqref{eq:telescoping} total $0+9+5=14$.

\myparagraph{Splitting wide gaps into slabs}
Scanning every candidate on every row would cost $O(gw)$ work.
One sequential \smawk{} call takes only $O(g+w)$ work but could still have linear span when a gap covers nearly all columns.
To limit the sequential cost, split the $w$ columns into $\lceil w/g\rceil$ slabs of width at most $g$.
Run sequential \smawk~\cite{smawk} independently on each slab and the same $g$ rows.
Each call takes $O(g)$ work.
For each row, reduce the slab winners in parallel.

For instance, the second gap in \cref{fig:gaps} gives four calls on the same three rows with column ranges $[1,3]$, $[4,6]$, $[7,9]$, and $[10,10]$.
Each row needs a reduction over four candidates.
In general the work and span per gap are
\[
 O\bigl(g\lceil w/g\rceil\bigr)=O(g+w),
 \qquad O\bigl(g+\log(w+1)\bigr).
\]
There are at most $R$ gaps, so \eqref{eq:telescoping} gives $O(n)$ total work.
A prefix sum of the output sizes $g\lceil w/g\rceil$ assigns disjoint space to the slab winners.
All gaps run concurrently, and $g<L^2$ bounds the span by $O(L^2)$, including the scan and parallel loops.

\FloatBarrier
We can now combine the three stages and account for the subdivision of wide inputs.

\begin{proof}[Proof of \cref{thm:basic}]
Set $n=r$.
For $c\le n$ the three stages of \cref{alg:basic} each use $O(n)$ work.
Their spans sum to
\[
 \underbrace{O(L(\log L)^2)}_{\text{column reduction}}
 +\underbrace{O(L^2)}_{\text{middle-row recursion}}
 +\underbrace{O(L^2)}_{\text{interpolation}}
 =O(L^2).
\]
If $h\ge n$, the only anchor is row zero and the middle-row search has just one level.
For $c>n$, each of the $\lceil c/n\rceil$ parallel calls has width at most $n$, so there is only one level of subdivision.
The slab containing the winner of a row returns that column, and the final reduction selects it.
The calls and reductions together cost $O(n\lceil c/n\rceil)=O(N)$ work.
The outer forks, joins, and reductions add $O(\log(c+1))$ span, giving $O(\log^2 N)$ span overall.
\end{proof}

\myparagraph{The cost of repeated compaction}
Even a faster sort would leave a bottleneck in \prune{}.
Two matched blocks contain $32H$ columns and lose exactly $H$.
Thus each round leaves at least $31m/32$ columns.
On a square matrix, reaching the stopping width $\Theta(n/L)$ takes $\Omega(\log L)$ rounds.
Each ends with a balanced compaction of span $\Omega(L)$ because $m=\Omega(n/L)$.
Forming new pairs requires the compacted array, so these compactions alone take $\Omega(L\log L)$ span in this implementation.

To eliminate columns without first matching blocks, we will allow each block to discard different columns on different row intervals.
The next section shows how this flexibility leads to an index for row queries.
\FloatBarrier

\section{Row-Minimum Queries in Tall Matrices}
\label{sec:localchoice}

In \cref{sec:basic} we knew the anchor rows before eliminating any columns.
We now prove \cref{thm:index}, which lets us choose a row \emph{after} preprocessing.
Let $L=\tightlog{n+1}$ and consider $n$ rows and $m\le L^\alpha$ columns for a fixed $\alpha>0$.
For example, if $m=L^4$, the $O(m)$ preprocessing budget is too small to store a winner for every row, and the $O(L)$ query budget is too small to scan every column.
We can meet both budgets by sharing candidate lists among consecutive rows.

\subsection{Candidate lists for row intervals}
\label{sec:records}

The index partitions the rows into consecutive intervals and stores one record per interval in row order.
For each interval $I$ we store its exclusive right endpoint and a list $C_I$ of at most $T=64L$ original columns in increasing order.
Writing $\opt(i)$ for the winning column of row $i$ in the input matrix, we require
\[
                 \opt(i)\in C_I \qquad\text{for every }i\in I.
\]
Rows in the same interval share a list even when they have different winners.

For example, take $M(i,j)=(i-j)^2$ for $0\le i,j\le3$.
Knowing that column 1 wins row 1, we can use monotonicity to form the following records.
\[
\begin{array}{c|ccc}
 \text{Row interval} &[0,1)&[1,2)&[2,4)\\ \hline
 \text{Right endpoint (exclusive)} &1&2&4\\
 \text{Candidate columns}&(0,1)&(1)&(1,2,3)
\end{array}
\]
To query row 2, find the first right endpoint strictly greater than 2.
Compare columns $1,2,3$ on that row and return column 2 and its value.
A query for row 3 reaches the same record but returns column 3 and its value.

With $O(m)$ records, binary search takes $O(\log(m+1))=O(\log(L+1))$ time.
A parallel minimum over the selected list then takes $O(L)$ work and $O(\log(L+1))$ span.
The challenge is to construct the index in $O(m)$ work and $O(L)$ span.
In particular, the \emph{sum} of the list lengths must be $O(m)$.

\subsection{Eliminating columns within a row interval}
\label{sec:interval-elimination}

A recursive call maintains a row interval $I$ and an ordered list $C$ containing every winner in $I$.
If $|C|\le T$, one record suffices.
Otherwise we solve a few rows exactly and recurse on the gaps between them, including any prefix and suffix.
Each gap may discard a different set of columns.
The following examples illustrate individual steps, ignoring the cutoff $T$.

\myparagraph{Elimination on opposite sides of a split}
Recall the columns $a<u<v<d$ of \cref{lem:four}.
An inversion $\tau(a,u)\ge\tau(v,d)$ lets us discard one inner column everywhere.
Consider the opposite order, with $\tau(a,u)=3$ and $\tau(v,d)=8$.
Place the columns at positions $1,5,7,9$ and use squared distances from row $i$ to these positions as entries.
The cost of a right column minus that of a left column decreases with $i$, so the matrix is totally monotone.
Here are five rows, with ties resolved to the right.
\[
\begin{array}{c|rrrr|c}
  i & a & u & v & d &\text{winner}\\ \hline
  0& 1&25&49&81&a\\
  3& 4& 4&16&36&u\\
  5&16& 0& 4&16&u\\
  7&36& 4& 0& 4&v\\
  8&49& 9& 1& 1&d
\end{array}
\]
Every column wins somewhere.
Yet above row 5 we can exclude $d$ because $v$ beats it, and below row 5 we can exclude $a$ because $u$ beats it.

Solving row 5 gives a second way to restrict the candidates.
Its winner $u$ confines the earlier winners to $[a,u]$ and the later ones to $[u,d]$.
Here this restriction already excludes both columns just identified.
To lower-bound the number of \emph{additional} deletions, we will count only pairs that remain intact after restriction.

\myparagraph{Using both lists from one walk}
Call the consecutive pairs processed by one walk a \emph{group}.
In \cref{sec:basic} we used only one of the two lists from each matched block.
Here we can use both lists from a single group.
For a label $s$, every pair in $\Hi$ rules out its right column on rows $i<s$ and every pair in $\Lo$ rules out its left column on rows $i\ge s$.

To see this step in isolation, take the first block of \cref{sec:blocks} as one group of 48 columns and use its seven anchors as our rows.
With pairs numbered from 1 and columns from 0, the walk returned
\[
        s=3,\qquad \Hi=(3,4,7),\qquad \Lo=(1,2,5).
\]
We solve row 3 across all 48 columns and apply the lists to the remaining intervals.
\[
\begin{array}{c|l|l}
  \text{Rows}&\text{Information used}&\text{Action in this interval}\\ \hline
  0,1,2 & \Hi\text{ gives }(4,5),(6,7),(12,13)&
      \text{Exclude }5,7,13\\
  3 & \text{All active columns}&\text{Record the winner}\\
  4,5,6 & \Lo\text{ gives }(0,1),(2,3),(8,9)&
      \text{Exclude }0,2,8
\end{array}
\]
The label $s=3$ selects the split row, while the list length $H=3$ gives the number of exclusions on each side.
In \eqref{eq:independent}, column 1 wins rows 3 and 4, but column 0 wins row 0.
Thus we must keep column 0 above the split even though we can discard it below.

By monotonicity, the winner of row 3 restricts the candidates to $[0,1]$ above it and $[1,47]$ below it.
In the lower gap, column 0 lies outside the range, but we can still eliminate 2 and 8.
We can detect these losses without keeping the lists $\Hi$ and $\Lo$.
For each intact pair, compare its columns on the first and last rows of the gap.
If the same column wins both comparisons, it wins throughout by \eqref{eq:tm}.
We call this the \emph{endpoint test}.

\myparagraph{Choice of split row}
An arbitrary split can leave every pair with a change of order in the same gap.
For instance, on seven rows give column $j$ cost $j$ before row 6 and $-j$ thereafter.
If we solve row 3, its winner 0 leaves the full range for rows $4,5,6$, where every pair switches.
The endpoint test removes neither member of any intact pair there.
All thresholds equal 6, so the approximate median is 6.
Solving that row lets us discard the right column of every intact pair above it.

\myparagraph{Combining the proposed rows}
Number the $q=|I|$ rows locally from zero.
For now, each walk uses all $q$ rows, so we take $H=\tightlog{q+1}$.
Partition $C$ from the left into groups of $8H$ disjoint pairs, with a possible incomplete tail.
Each complete group runs a walk and proposes the row $\min(s,q-1)$.
If $s=q$, the high pairs certify losses above the last row, and there is no lower gap.
If $s=0$, there is no upper gap.
Sort the proposals, remove duplicates, and use \cref{thm:basic} once to find the winners of all proposed rows across \emph{all} columns of $C$, including the tail.

Suppose four groups on seven rows propose $3,6,3,1$ in column order.
We solve rows $1,3,6$ once each, leaving three gaps.
Each gap lies entirely on one side of every proposal.
The table shows which list certifies losses for each group in each gap.
\[
\begin{array}{c|cccc}
    & \text{Group 1} & \text{Group 2} & \text{Group 3} & \text{Group 4}\\
  \text{Proposed row} & 3 & 6 & 3 & 1\\ \hline
  \text{Gap }\{0\} & \Hi & \Hi & \Hi & \Hi\\
  \text{Gap }\{2\} & \Hi & \Hi & \Hi & \Lo\\
  \text{Gap }\{4,5\} & \Lo & \Hi & \Lo & \Lo
\end{array}
\]
For instance, rows 4 and 5 lie above the proposal of group 2 and below the other three.
After restricting a gap to its bounding winners, the endpoint test detects every indicated loss in every group wholly inside the range.
The gaps can then recurse independently.

A walk on all $n$ rows takes $8L$ sequential steps.
A gap can lose a constant fraction of its columns while retaining nearly all its rows.
A full walk in this gap would again take $\Theta(L)$ span.
We next show how to shorten the walks while retaining a guarantee of progress in every gap.
\FloatBarrier

\subsection{Selecting split rows by sampling}
\label{sec:precision}

By \cref{lem:sep}, a walk on fewer than $2^d$ sampled rows needs only $8d$ pairs and $O(d)$ sequential steps.
We call the positive integer $d$ its \emph{precision}.
Each sample threshold corresponds to an interval of possible full thresholds.
For the approximate median of the sample thresholds, we propose up to two rows delimiting this interval.
The two lists still certify losses on opposite sides.
The endpoint test might remove nothing inside the interval, but at most $\lfloor q/2^d\rfloor$ unsolved rows remain there.

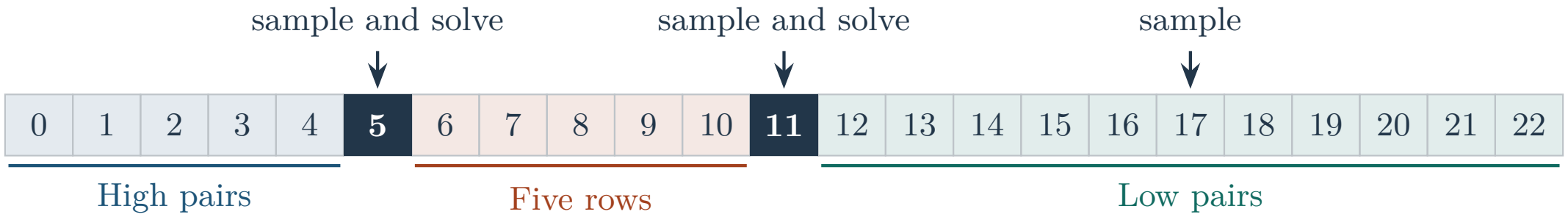
\begin{figure}[htb]
\centering
\begin{tikzpicture}[x=.61cm,y=1cm,font=\footnotesize,>=Stealth]
\foreach \a/\b/\col in {0/5/blueink,6/11/orangeink,12/23/tealink}
  \fill[\col!12] (\a,0) rectangle (\b,.55);
\foreach \j in {0,...,22}{
  \draw[ink!30] (\j,0) rectangle ++(1,.55);
  \node[text=ink] at (\j+.5,.275) {\j};
}
\foreach \x in {5,11}{
  \fill[ink] (\x,0) rectangle ++(1,.55);
  \node[white,font=\footnotesize\bfseries] at (\x+.5,.275) {\x};
}
\foreach \x/\desc in {5/{sample and solve},11/{sample and solve},17/{sample}}
  \draw[<- ,ink,thick] (\x+.5,.6) -- ++(0,.34) node[above] {\desc};
\foreach \a/\b/\col/\desc in {0/5/blueink/{High pairs},6/11/orangeink/{Five rows},12/23/tealink/{Low pairs}}{
  \draw[thick,\col] (\a+.05,-.09) -- (\b-.05,-.09);
  \node[text=\col] at ({(\a+\b)/2},-.38) {\desc};
}
\end{tikzpicture}
\caption{Of the three sampled rows, the group with label $s=1$ proposes rows 5 and 11 for exact search. The high pairs rule out their right columns above row 5, and the low pairs rule out their left columns below row 11. Five rows lie between the proposals.}
\label{fig:coarse}
\end{figure}

\myparagraph{Example with three sampled rows}
Let $q=23$ and $d=2$.
Sample rows $5,11,17$.
For a pair of columns, write $\tau$ for the number of rows on which the left column wins and $\sigma$ for the number of sampled rows on which it wins.
\[
\begin{array}{c|ccc|c}
 \text{Full threshold }\tau & \text{Winner at 5} &\text{Winner at 11}&
  \text{Winner at 17}&\text{Sample threshold }\sigma\\ \hline
 0,\ldots,5   &\text{right}&\text{right}&\text{right}&0\\
 6,\ldots,11  &\text{left}&\text{right}&\text{right}&1\\
 12,\ldots,17 &\text{left}&\text{left}&\text{right}&2\\
 18,\ldots,23 &\text{left}&\text{left}&\text{left}&3
\end{array}
\]
Thus $\sigma=\lfloor\tau/6\rfloor$.
Apply \cref{lem:sep} with $R=3$ and $H=d=2$ to a group of 16 pairs.
Suppose it returns the label $s=1$.
The two high pairs satisfy $\sigma\ge1$, so $\tau\ge6$ and the right column loses through row 5.
The two low pairs satisfy $\sigma\le1$, so $\tau\le11$ and the left column loses from row 11 onward.
We propose rows 5 and 11 for an exact search across all active columns (\cref{fig:coarse}).

\myparagraph{Why one proposal can be insufficient}
Suppose every pair switches at row 9.
For instance, column $j$ could have cost $j$ before row 9 and $-j$ thereafter.
Then all sample thresholds equal 1.
If we solve only row 5, its winner is the first column, so the entire column range remains on rows 6 through 22.
Every pair changes order there.
If we solve only row 11, the last column wins and the same problem arises on rows 0 through 10.
Solving both confines the changes of order to the gap from row 6 through row 10.
Even if all columns survive there, the row count has dropped by a factor of at least $2^d=4$.

\myparagraph{Sampling rule}
Number the $q\ge1$ current rows locally from zero and put
\[
 G=\lfloor q/2^d\rfloor+1,\qquad R=\lfloor q/G\rfloor.
\]
Here $G$ is the spacing and $R$ is the sample size.
Since $1\le G\le q$ and $G>q/2^d$, we have $1\le R<2^d$.
Sample rows
\[
              G-1,\ 2G-1,\ \ldots,\ RG-1.
\]
Exactly $\sigma=\lfloor\tau/G\rfloor$ sampled rows precede the switch, even when $\tau=q$.
To test $\sigma\le i$ for $0\le i<R$, compare the columns on row $(i+1)G-1$.
Thus the walk can query the sample without enumerating it.

\begin{lemma}[Sampled thresholds]\label{lem:coarse}
Apply \cref{lem:sep} with $H=d$ to the sample thresholds of $8d$ pairs, obtaining a label $s$.
The group proposes the rows
\begin{equation}
         x=sG-1,\qquad y=(s+1)G-1 ,
         \label{eq:coarse}
\end{equation}
omitting any outside $[0,q)$.
On every consecutive interval containing no proposed row of the group, either at least $d$ distinct pairs in the group have a fixed winner throughout the interval or the interval has at most $\lfloor q/2^d\rfloor$ rows.
Finding the proposals costs $O(d)$ work and span.
\end{lemma}
\begin{proof}
Each of the $d$ high pairs has $\sigma\ge s$, hence $\tau\ge sG$.
Its right column loses on every row through $x$.
Each of the $d$ low pairs has $\sigma\le s$, hence $\tau\le(s+1)G-1$.
Its left column loses on every row from $y$ onward.
Only rows strictly between $x$ and $y$ can escape both guarantees, and there are at most $G-1=\lfloor q/2^d\rfloor$ such rows.

At least one proposal is valid because $R\ge1$.
When $s=0$, we omit $x=-1$ and there are $G-1$ rows before $y$.
When $s=R$, we omit $y\ge q$ and there are $q-RG<G$ rows after $x$.
The cost follows from the walk and constant-time evaluation of its probes.
\end{proof}

For $G=1$ the two potential proposals are consecutive, with no intervening rows.
Although one split suffices at full precision as in \cref{sec:interval-elimination}, we use \eqref{eq:coarse} at every precision.

\subsection{Recursive construction of the index}
\label{sec:framework}

Consider a call with $q$ rows, $w=|C|>T$ active columns, and precision $1\le d\le L$.
Pair consecutive positions of $C$ starting at zero and divide the pairs into groups of $8d$.
Each complete group proposes rows by \cref{lem:coarse}.
Sort all proposals and remove duplicates.
Use \cref{thm:basic} once on the distinct rows and all $w$ columns, including any incomplete tail.
Each solved row becomes a record with a singleton list.

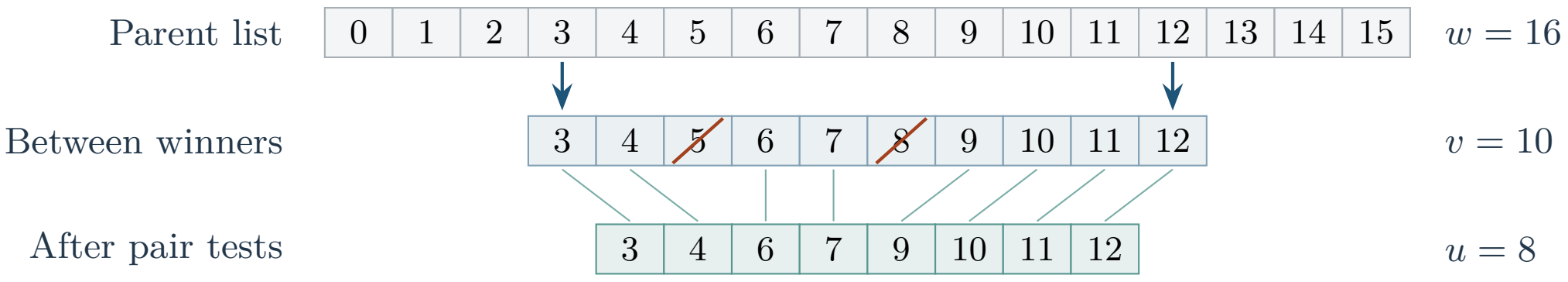
\begin{figure}[htb]
\centering
\begin{tikzpicture}[x=.58cm,y=.66cm,font=\small,>=Stealth]
\foreach \y/\title in {2.8/{Parent list},1.4/{Between winners},0/{After pair tests}}
  \node[anchor=east,text=ink] at (-.4,\y+.32) {\title};
\foreach \j in {0,...,15}{
  \pgfmathtruncatemacro{\next}{\j+1}
  \filldraw[draw=ink!40,fill=ink!5] (\j,2.8) rectangle (\next,3.44);
  \node[font=\footnotesize] at (\j+.5,3.12) {\j};
}
\foreach \j in {3,...,12}{
  \filldraw[draw=blueink!55,fill=blueink!9] (\j,1.4) rectangle ++(1,.64);
  \node[font=\footnotesize] at (\j+.5,1.72) {\j};
}
\foreach \j in {3,12}{
  \draw[->,blueink,thick] (\j+.5,2.74)--(\j+.5,2.11);
}
\foreach \j in {5,8}{
  \draw[orangeink,thick] (\j+.13,1.43)--(\j+.87,2.01);
}
\foreach \j/\x in {3/4,4/5,6/6,7/7,9/8,10/9,11/10,12/11}{
  \draw[tealink!55] (\j+.5,1.35)--(\x+.5,.68);
  \filldraw[draw=tealink!70,fill=tealink!10] (\x,0) rectangle ++(1,.64);
  \node[font=\footnotesize] at (\x+.5,.32) {\j};
}
\foreach \y/\desc in {2.8/{w=16},1.4/{v=10},0/{u=8}}
  \node[anchor=west,text=ink] at (16.3,\y+.32) {$\desc$};
\end{tikzpicture}
\caption{The three widths of a gap, ignoring the cutoff $T$ for illustration. In a list of $w=16$ columns, winners at positions 3 and 12 delimit $v=10$ candidates. If 5 and 8 lose to 4 and 9, respectively, on both endpoint rows, $u=8$ candidates survive. Positions 3 and 12 survive because their mates lie outside the range.}
\label{fig:gap-widths}
\end{figure}

\myparagraph{Restricting and filtering the candidate columns}
For each nonempty gap $J$ of unsolved rows, we distinguish three widths (\cref{fig:gap-widths}).
\begin{enumerate}
\item The parent list $C$ has width $w$, common to all gaps.
\item Restrict $C$ to the range $V$ between the winners of the neighboring solved rows, including both endpoints.
A missing bound defaults to the corresponding end of $C$.
If $v=|V|\le T$, store $V$ and stop on $J$.
\item Otherwise, compare each intact pair in $V$ on the first and last rows of $J$.
Whenever the same column wins both tests, discard its mate.
Keep unpaired columns and compact the list in order.
The surviving list $C'$ has width $u=|C'|$.
\end{enumerate}

The test uses the \emph{parent's} pairs.
For instance, if $V$ starts at position 5, leave position 5 unpaired and test $(6,7),(8,9),\ldots$.
Only the next recursive call forms new pairs.
In particular, the endpoint test detects every guaranteed loss in a complete group inside $V$.

\begin{lemma}[Reduction in rows or columns]\label{lem:gap-progress}
The construction preserves the winner of every row in its candidate list.
For every nonempty gap $J$ with $v>T$,
\[
          |J|\le\lfloor q/2^d\rfloor
          \qquad\text{or}\qquad
          u\le (31/32)v.
\]
\end{lemma}
\begin{proof}
Monotonicity confines each gap winner to $V$.
By \eqref{eq:tm}, a pair with the same winner on the first and last rows has that winner throughout the gap.
Thus neither restriction nor filtering discards a gap winner.

If $|J|<G$, the first bound holds.
Otherwise, $J$ is too long for the short-interval alternative of \cref{lem:coarse}.
It contains no proposal of \emph{any} group.
Hence each complete group wholly inside $V$ supplies at least $d$ losses detected by the endpoint test.
Fewer than $16d$ columns at each end of $V$ can fall outside such groups, including any incomplete tail.
Since $v>T=64L\ge64d$, at least half of $V$ lies in complete groups.
Removing at least $d$ of every $16d$ such columns eliminates at least $v/32$ columns in all.
\end{proof}
\FloatBarrier

\myparagraph{Choosing the precision of the next walk}
A walk at precision $d$ costs $O(d)$ span.
By \cref{lem:gap-progress}, either the logarithm of the row count drops by at least $d$ or filtering removes a constant fraction of $V$.
In the first case the drop pays for the walk.
In the second case we aim to shorten successive walks geometrically, down to a minimum precision.

Start at precision $d=L$.
Keep $L$ and $T=64L$ fixed throughout the recursion.
For a gap with $v>T$ and $u$ surviving columns, set
\begin{equation}
        d'=\max\{D,\lceil du/v\rceil\},
        \qquad D=\lceil\sqrt L\rceil .
        \label{eq:precision}
\end{equation}
The lower bound $D$ leaves enough span for sorting and basic search in each call (\cref{lem:local-cost}).

The choice of denominator is important.
Restriction from $w$ to $v$ divides the parent list among the gaps.
Only filtering from $v$ to $u$ eliminates columns \emph{within} a gap.
Ignoring rounding and the lower bound $D$, setting $d'=du/v$ preserves the number of groups allocated to the gap, since
\[
               \frac{u}{16d'}=\frac{v}{16d}.
\]
For example, if filtering leaves half the columns, we can halve the walk length.
Using $w$ in the denominator would give \emph{each} child as many groups as the entire parent.
This distinction will be central to the work bound.

\begin{algorithm}[htb]
\caption{\textsc{Index}$(I,C,d)$ for a row interval and an ordered list of original columns}
\label{alg:index}
\In{Initially $I=[0,n)$, $C=(0,\ldots,m-1)$ and $d=L$.}
\Out{A partition of $I$ into intervals with candidate lists, in row order.}
\If{$|C|\le T$}{\Return the single record $(I,C)$\;}
$q\gets |I|$, \quad $G\gets\lfloor q/2^d\rfloor+1$\;
\ParFor{each complete group of $16d$ consecutive columns in $C$}{
  Run \sepwalk{} on its $8d$ pairs and local rows $G-1,2G-1,\ldots<q$ with $H=d$\;
  Propose the valid rows from \eqref{eq:coarse}, translated back into $I$\;
}
Sort and deduplicate the proposals, then solve these rows on $C$ by \cref{thm:basic}\;
Give each solved row a singleton list containing its winner\;
\ParFor{each nonempty gap $J$}{
  Take the inclusive range $V$ in $C$ between the adjacent winners, extending missing bounds to the ends\;
  \eIf{$|V|\le T$}{Record $(J,V)$\;}{
    Filter $V$ by testing intact parent pairs at the first and last rows of $J$, obtaining $C'$\;
    Use \textsc{Index}$(J,C',\max\{D,\lceil d\,|C'|/|V|\rceil\})$ for this gap\;
  }
}
\Return the solved rows interleaved with the gap records in row order\;
\end{algorithm}

\subsection{Work and span of index construction}

We first bound the cost of one call, then sum the spans along a path.
For the total work we use the fact that consecutive candidate ranges overlap in at most one endpoint.

\begin{lemma}[Cost of one call]\label{lem:local-cost}
At a call of \cref{alg:index} with $w>T$ active columns, the operations at this node, excluding recursive calls on gaps, cost $O(w)$ work and $O(d)$ span.
This includes writing the lists of any terminal children.
\end{lemma}
\begin{proof}
Store the $w$ active columns in an array.
Since $w\le m\le L^\alpha$ for fixed $\alpha$ and $d\ge D=\lceil\sqrt L\rceil$,
\[
       \log^2(w+1)=O(\log^2(L+1))=O(\sqrt L)=O(d).
\]
There are at most $w/(16d)$ walks.
Each uses $O(d)$ work and span on an implicit sample with constant-time access.
The walks produce at most $w/(8d)$ proposals in total.
Sort the halves recursively in parallel, breaking ties by input position.
To merge them, each item finds by binary search how many items in the opposite half precede it.
Adding this count to its position in its own half gives its position in the merged array.
Each level uses $O((w/d)\log(w+1))$ work and $O(\log(w+1))$ span.
Thus sorting costs $O((w/d)\log^2(w+1))=O(w)$ work and $O(\log^2(w+1))=O(d)$ span.
A scan removes duplicates.
With $p\le w$ distinct proposed rows, \cref{thm:basic} solves the $p\times w$ submatrix in $O(w)$ work and $O(d)$ span.
The row list and $C$ translate each probe back to the input matrix.

Write $z_1\le\cdots\le z_p$ for the winning positions of the solved rows in $C$.
Set $z_0=0$ and $z_{p+1}=w-1$ for the two outer gaps.
A gap $J$ between positions $z_j$ and $z_{j+1}$ has width $v_J=z_{j+1}-z_j+1$ before filtering, so
\begin{equation}
   \sum_{J}(v_J-1)\le\sum_{j=0}^{p}(z_{j+1}-z_j)=w-1 .
   \label{eq:widths}
\end{equation}
Skipping empty gaps can only decrease the sum.
Adding back one column for each of at most $p+1$ gaps gives $\sum_J v_J\le w+p$.
All endpoint tests, compactions, and copies of terminal lists therefore cost $O(w)$ work and $O(\log(w+1))$ span.
The same bounds cover the binary forks and joins.
\end{proof}

\begin{lemma}[Sum of precisions along a path]\label{lem:path-sum}
On any root-to-leaf path of \cref{alg:index}, the sum of the precisions of the nonterminal calls is $O(L)$.
\end{lemma}
\begin{proof}
Charge each nonterminal call except the last to the edge leading to the next call on the path.
Write $q'$ for the child's row count.
On edges with $q'\le q/2^d$, we have
$d\le\log q-\log q'$.
The row count never increases, so all these edges together contribute at most $\log n$.

On every other edge, \cref{lem:gap-progress} gives $u\le(31/32)v\le(31/32)w$.
The update \eqref{eq:precision}, including rounding and the lower bound $D$, gives
\[
        d'\le (31/32)d+D,
        \qquad
        d\le32(d-d')+32D.
\]
The precision never increases because $u\le v$ and $d\ge D$.
Hence the drops $d-d'$ on these edges sum to at most $L$.
The width also never increases, and each of these edges reduces it by a constant fraction.
Thus there are only $O(\log(m+1))$ such edges.
Including at most $L$ for the last nonterminal call yields
\[
  \sum_{\text{path}}d
   =O(L+D\log(m+1))
   =O(L+\sqrt L\log(L+1))=O(L).
\]
\end{proof}

To bound the total work, we need to control how much of the parent's work can recur in different gaps.
Give each nonterminal call weight
\[
                \mu=\frac{w-1}{d}.
\]
Up to a constant factor this counts groups.
Subtracting one counts the spaces between consecutive columns, which the gaps divide without overlap by \eqref{eq:widths}.

\begin{lemma}[Total construction work]\label{lem:local-work}
The entire recursion of \cref{alg:index} uses $O(m)$ work.
\end{lemma}
\begin{proof}
Consider a nonterminal child with $u$ surviving columns from a restricted range of width $v$.
By $d'\ge du/v$ and $u\le v$,
\[
  \mu'=\frac{u-1}{d'}
  \le \frac{v}{d}\left(1-\frac1u\right)
  \le \frac{v-1}{d}.
\]
Summing over the nonterminal children and applying \eqref{eq:widths} gives $\sum_J\mu'_J\le\mu$.

For a nonterminal call, let $S$ be the maximum sum of precisions on a path from that call to a leaf, counting only nonterminal calls.
We prove by induction that the work of its subtree is at most $c_0\mu S$ for a fixed constant $c_0$.
By \cref{lem:local-cost}, the local work, including all terminal children, is at most $c_0\mu d$ for sufficiently large $c_0$, since $\mu d=w-1$.
Each nonterminal child has path sum at most $S-d$.
Thus the total work is at most
\[
        c_0\mu d+\sum_J c_0\mu'_J(S-d)\le c_0\mu S.
\]
This also covers a call with no nonterminal children.
At a nonterminal root, $\mu=(m-1)/L$ and $S=O(L)$ by \cref{lem:path-sum}, so the work is $O(m)$.
If the root itself is terminal, storing its single list costs $O(m)$ directly.
\end{proof}

\begin{proof}[Proof of \cref{thm:index}]
The root contains every row and column.
Each nonterminal call has $w>T=64L\ge16d$ columns, so at least one complete group proposes a valid row.
By \cref{thm:basic}, we solve each proposed row exactly.
By \cref{lem:gap-progress}, the remaining gaps retain all their winners.
Each recursive call receives strictly fewer rows than its parent.
Thus the algorithm terminates with a partition satisfying the invariant of \cref{sec:records}.

\myparagraph{Parameter computation}
When $m$ is small, computing $L$ one bit at a time could exceed the work budget.
Since $L$ is the bit length of $n$, count bits by successive shifts, stopping after $\lceil m/64\rceil$ bits.
If we reach this cutoff, then $m\le64L$ and we immediately return one list of all columns.
Otherwise we know $L$ exactly and $L=O(m)$.
A loop up to $\lceil\sqrt L\rceil$ now suffices to compute $D$ within the bounds.
All descendants reuse $L,D,T$.

\myparagraph{Index layout}
We need all records in row order for binary search.
To avoid copying lists at every level, each call keeps pointers to its records and children and returns its record count.
A second traversal uses prefix sums of these counts to assign final output offsets.
It writes each endpoint and list pointer once, leaving the lists where they were produced.
The traversals use $O(w)$ local work and $O(\log(w+1))$ local span at nonterminal calls.
Thus \cref{lem:local-cost,lem:path-sum,lem:local-work} give $O(m)$ total work and $O(L)$ span.
A terminal root can copy its $m$ columns in parallel within the same bounds.
Writing the output is included in this work, so the index occupies $O(m)$ words, including all list entries.

\myparagraph{Row queries}
For row $i$, binary search for the first exclusive right endpoint greater than $i$.
The $O(m)$ records give $O(\log(m+1))=O(\log(L+1))$ search time.
A parallel minimum over the associated list of at most $T$ columns, with ties broken as in \cref{sec:witness}, returns the exact value and winning column.
The total query cost is $O(L)$ work and $O(\log(L+1))$ span.
Independent queries can read the same table concurrently.
\end{proof}

\myparagraph{Span on wide matrices}
Even if searching the proposed rows took no time, applying \cref{alg:index} directly to all $n$ columns of a square matrix can take $\Omega(\log^2 n)$ span.
The cost comes from starting a new parallel loop on many groups at each level.

Take $n$ to be a sufficiently large power of two and give every row the same entries
\[
               0,\quad n-1,\quad n-2,\quad\ldots,\quad 1 .
\]
The left column wins in the first pair.
Every other pair has threshold zero.
Since $d\ge D\ge2$, no group has enough high pairs for a positive label.
Every group therefore returns $s=0$ and proposes only row $G-1$.
Column 0 wins there.
In the gap below that row the restricted range still contains all columns.
The endpoint tests remove one column of each pair, leaving the same relative order on half as many columns.
The gap contains $q-G\ge q/2-1$ rows.

Follow this gap for the first $\lfloor(\log n)/2\rfloor$ calls.
After $j$ such steps at least $n/2^j-2$ rows remain, and the width stays at least $\sqrt n$.
Each call starts a fresh parallel loop on $\Omega(\sqrt n/L)$ groups.
A binary fork tree for these tasks alone needs $\Omega(\log n)$ span.
The next call waits for the new candidate list, giving $\Omega(\log^2 n)$ span on this input for this implementation.

We therefore build the index independently on narrow blocks of columns.
To combine these indices, it suffices to find the interval of rows won by each block.
\FloatBarrier

\section{Optimal Parallel Matrix Search}
\label{sec:grid}

We now combine the two previous results to prove \cref{thm:main}.
We partition the columns into fixed blocks and build one index per block by \cref{thm:index}.
Even if we already knew the winning block of every row, querying its index once per row would give only an $O(n\log n)$ work bound on an $n\times n$ matrix.
Instead, we use the indices to find where the winning block changes.
Within each winning block we solve the assigned rows in batches by \cref{thm:basic}.

Let $n=\max\{r,c\}$ and $L=\tightlog{n+1}$.
We view the input as an $n\times n$ matrix $M$ by repeating the last row or column as needed.
Mapping indices on access implements the repetitions in constant time per entry.
The rightmost tie rule favors the last copy of a repeated column and preserves \eqref{eq:tm}.
After the search we discard extra rows and map copies back to the original column.

\subsection{The interval of rows won by each block}
\label{sec:width-rule}

Partition the columns into $K=\lceil n/B\rceil$ consecutive blocks $C_0,\ldots,C_{K-1}$ of width $B=L^6$, allowing a shorter last block.
These blocks stay fixed throughout the search. The groups of pairs in \cref{sec:framework} are local to the construction of each index.
We choose $B$ to pay for $O(L^6)$ work per block on average in the boundary search.
If $n\le B$, we can use basic search directly. Assume for now that $n>B$.

Each block acts as one column of a \emph{virtual matrix} $A$ with entries
\[
      A(i,j)=\min_{u\in C_j}(M(i,u),-u).
\]
In parallel, build an index on all $n$ rows of each block.
By \cref{thm:index} with $\alpha=6$, we can now evaluate any entry of $A$ in $O(L)$ work and $O(\log(L+1))$ span.

\begin{lemma}[Total monotonicity of block minima]\label{lem:virtual}
The virtual matrix $A$ is totally monotone under lexicographic comparison.
\end{lemma}
\begin{proof}
If a right block beats a left block on row $i$, one column of the right block beats every column of the left block there.
By \eqref{eq:tm} all these comparisons persist on every later row.
The winner within the right block may change, but the right block continues to beat the left block.
\end{proof}

\begin{figure}[hb]
\centering
\begin{tikzpicture}[x=1cm,y=-.248cm,font=\small,>=Stealth]
\foreach \start/\titletext in {0/{Index each block},5.3/{Find the boundaries},10.6/{Recover the winners}}{
  \node[font=\small\bfseries,text=ink] at (\start+1.9,-3.9) {\titletext};
  \foreach \j in {0,...,3}{
    \node[font=\footnotesize,text=ink] at (\start+\j+.4,-1.35) {$C_{\j}$};
    \draw[ink!50] (\start+\j,0) rectangle ++(.8,10);
  }
}
\foreach \j in {0,...,3}{
  \filldraw[fill=blueink!8,draw=blueink] (\j,0) rectangle ++(.8,10);
  \foreach \x in {.2,.4,.6} \draw[blueink!35] (\j+\x,0) -- ++(0,10);
}
\foreach \j/\a/\b/\col in {0/0/3/blueink,1/3/5/orangeink,3/5/10/tealink}{
  \foreach \start in {5.3,10.6}{
    \filldraw[fill=\col!12,draw=\col,thick] (\start+\j,\a) rectangle (\start+\j+.8,\b);
  }
  \node[font=\scriptsize,text=\col] at (5.7+\j,{(\a+\b)/2}) {$C_{\j}$};
}
\foreach \j/\i/\x in {0/0/0,0/1/1,0/2/2,1/3/0,1/4/3,3/5/0,3/6/0,3/7/1,3/8/2,3/9/3}
  \fill[ink] (10.7+\j+.2*\x,\i+.5) circle (1.45pt);
\foreach \x in {3.98,9.28} \draw[->,ink,thick] (\x,5) -- ++(1.12,0);
\node[text=ink,font=\footnotesize] at (1.9,11.75) {One index per block};
\node[text=ink,font=\footnotesize] at (7.2,11.75) {$(0,3,5,5,10)$};
\node[text=ink,font=\footnotesize] at (12.5,11.75) {One answer per row};
\end{tikzpicture}
\caption{The three stages of optimal search on ten rows and four blocks of illustrative width.
The middle panel gives the boundary array. The repeated $5$ means that $C_2$ wins no rows.
The dots show the winning columns found by basic search in the three nonempty intervals.}
\label{fig:blocks-to-rows}
\end{figure}
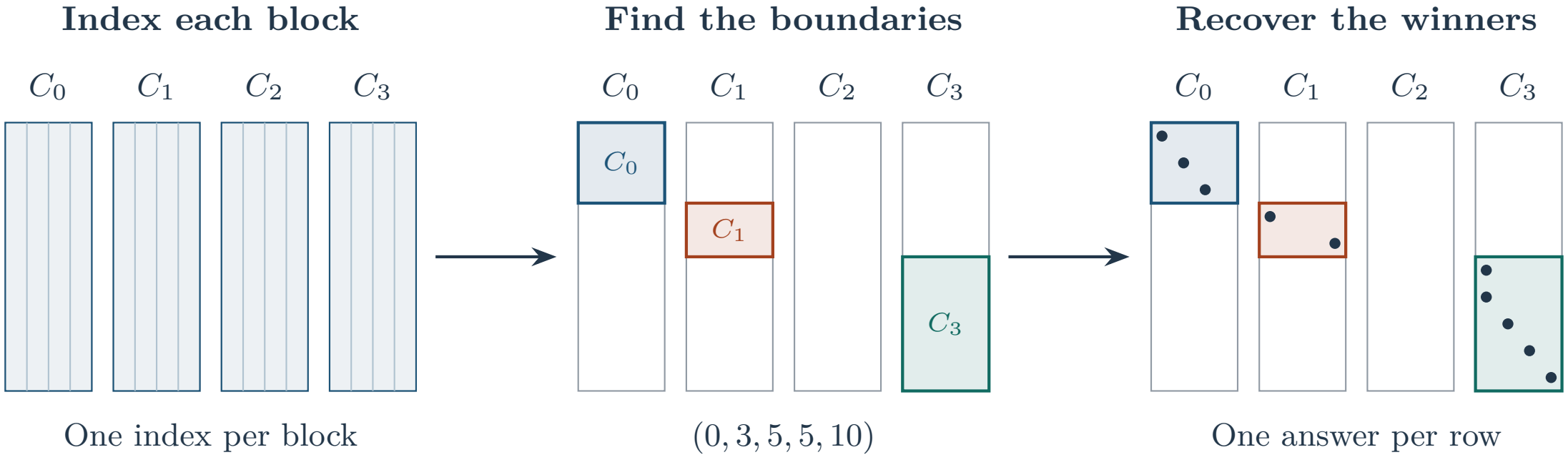

The winning block number is therefore nondecreasing.
Each block wins a single interval, possibly empty.
Our next task is to find the endpoints of these intervals (\cref{fig:blocks-to-rows}).

\myparagraph{Boundary array}
Our recursive procedure \textsc{Boundaries} takes $q$ rows in increasing order and $t$ consecutive blocks.
Number the rows and blocks locally from zero.
Let $W(x)$ denote the block that wins row $x$ among these $t$ blocks.
The procedure returns an array of $t+1$ entries defined by
\begin{equation}
     P[j]=\bigl|\{x:W(x)<j\}\bigr|,\qquad 0\le j\le t .
     \label{eq:cuts}
\end{equation}
The first $j$ blocks win precisely the first $P[j]$ rows.
In particular, $P[0]=0$, $P[t]=q$, and block $j$ wins $[P[j],P[j+1])$ for $0\le j<t$.

In \cref{fig:blocks-to-rows}, the winners $(0,0,0,1,1,3,3,3,3,3)$ give $P=(0,3,5,5,10)$.
The repeated $5$ records the empty interval of block~2.
To recover $W(x)$, binary search for the \emph{last} index $j$ with $P[j]\le x$.
For $x=5$ this picks the second $5$, giving block~3.

\subsection{Merging two groups of blocks}

Why not simply find where each block first beats its left neighbor?
Consider four blocks whose minimum values on rows $x=0,\ldots,9$ are
\[
             10,\qquad 13-x,\qquad 19-2x,\qquad 23-3x .
\]
With ties broken to the right, these values give the winners in \cref{fig:blocks-to-rows}.
The adjacent pairs switch at rows $3$, $6$, and $4$.
None switches at row $5$, where the winner jumps from block~1 to block~3.

Compare the two groups $X=(C_0,C_1)$ and $Y=(C_2,C_3)$.
Recursion on each group gives its local boundaries on all ten rows,
\[
             P^X=(0,3,10),\qquad P^Y=(0,4,10).
\]
To find a group's minimum on a given row, binary search its array for the local winning block and query that block's index.
This \emph{group query} uses only the returned array and one index, regardless of the recursion depth.
At row~5, the two searches identify $C_1$ and $C_3$.
Both minima have value $8$, so $C_3$ wins the tie and $Y$ wins the row.

\myparagraph{Finding the first row won by the right group}
The rows won by $Y$ form a suffix. Let $D$ be its first row, or the row count if the suffix is empty.
A comparison at row $x$ tells us whether $D\le x$.
On $n$ rows, binary search could require $L$ successive comparisons.
Even for two single blocks, the resulting span bound of $O(L\log(L+1))$ exceeds our target.
We shorten the search in two ways.

First, \emph{bracket the boundary using sampled rows}.
In parallel with the two group calls, run a third call on all four blocks but only rows $2,5,8$, the last row of each complete batch of three.
The sample winners are $0,3,3$, giving $Q=(0,1,1,1,3)$.
The entry $Q[2]=1$ says that $X$ won exactly one sample.
It won row~2 and lost row~5.
Only $3,4,5$ remain as possible values of $D$.

Second, \emph{test multiple rows in parallel}.
Comparing the groups on rows $3$ and $4$ gives two wins for $X$, leaving $D=5$.
We can now recover block~1's interval even though it won no sample (\cref{fig:boundary-trials}).

\begin{figure}[htb]
\centering
\begin{tikzpicture}[x=.95cm,y=.68cm,font=\small]
\foreach \j in {2,5,8}
  \fill[blueink!11] (\j-.48,1.6) rectangle ++(.96,1.86);
\fill[orangeink!11] (2.52,.54) rectangle (4.48,3.46);
\foreach \y/\txt in {3/Row,2/Sample winners,1/Trial winners,0/All winners}
  \node[anchor=east,font=\small\bfseries,text=ink] at (-.68,\y) {\txt};
\foreach \j in {0,...,9} \node[text=ink] at (\j,3) {\j};
\foreach \j/\v in {2/0,5/3,8/3} \node[blueink,font=\bfseries] at (\j,2) {\v};
\foreach \j in {3,4} \node[orangeink,font=\bfseries] at (\j,1) {1};
\foreach \j/\v in {0/0,1/0,2/0,3/1,4/1,5/3,6/3,7/3,8/3,9/3}
  \node[ink] at (\j,0) {\v};
\draw[ink!45] (-.5,.5)--(9.5,.5);
\draw[tealink,thick] (4.5,.5)--(4.5,-.55);
\node[tealink,anchor=north,font=\footnotesize] at (4.5,-.55) {$D=5$};
\end{tikzpicture}
\caption{Merging groups $X=(C_0,C_1)$ and $Y=(C_2,C_3)$ with sample spacing three.
The entries show winning block numbers. The samples at rows 2 and 5 bracket the change from $X$ to $Y$.
Both intervening trials favor $C_1$, so $Y$ starts winning at row 5.
The bottom line expands the answer for illustration.}
\label{fig:boundary-trials}
\end{figure}

\myparagraph{Restricting each group to its winning interval}
Group $X$ wins $[0,5)$, so we clip $P^X$ to $(0,3,5)$.
Group $Y$ wins $[5,10)$, so we clip $P^Y$ to $(5,5,10)$.
In particular, $C_2$ wins within $Y$ only before row 4, when $X$ wins globally.
Joining the two arrays at their shared endpoint gives $(0,3,5,5,10)$ without inspecting any further rows.
\FloatBarrier

\subsection{Recursive boundary search}
\label{sec:merge}

We now generalize the merge to $k$ groups.
We sample every $s$-th row and refine each boundary by splitting its possible positions into at most $g$ parts per round.
The example used $k=2$ and $s=g=3$ for illustration.
We choose the parameters after describing the merge.

\myparagraph{Parallel recursive calls}
A call with no rows returns $t+1$ zeros. A call with one block returns $(0,q)$.
Otherwise let $k\ge2$ divide $t$ and let $s,g\ge2$ be integers.
Partition the $t$ blocks into $k$ consecutive groups of $b=t/k$ blocks each.
Start the following $k+1$ calls \emph{together}.
\begin{itemize}
\item For each group $a=0,\ldots,k-1$, obtain its local boundary array $P^{(a)}$ on all $q$ rows.
These arrays let us compare the groups at any row.
\item Obtain the boundary array $Q$ for all $t$ blocks on the sample of rows $s-1,2s-1,\ldots<q$.
This array narrows the search for every group boundary.
\end{itemize}
All calls share the block indices. A call stores a block offset, $t$, $q$, and a stride $\rho$, initially 1.
Local row $x$ maps to row $(x+1)\rho-1$ of $M$.
Group calls keep $\rho$, and nonempty sample calls multiply it by $s$.

\myparagraph{Bounds from the row sample}
Let $D_j=P[jb]$ count the rows won by the first $j$ groups.
We know $D_0=0$ and $D_k=q$.
For $1\le j<k$, the first $j$ groups win the prefix $[0,D_j)$.
Counting the samples in this prefix as in \cref{sec:precision} gives
\begin{equation}
 z_j=Q[jb]=\lfloor D_j/s\rfloor,
 \qquad
 sz_j\le D_j\le \min\{q,s(z_j+1)-1\}.
 \label{eq:bracket}
\end{equation}
There are at most $s$ candidate integers, even when $q<s$ and the sample is empty.

\myparagraph{Parallel refinement of the boundaries}
To test $D_j\le x$, query all $k$ groups at $x$ in parallel and reduce their answers to the least key.
If group $a$ wins, then $D_j\le x$ exactly when $a\ge j$, since the first $j$ groups win precisely $[0,D_j)$.

Split a bracket of $u>1$ positions into $f=\min\{g,u\}$ parts.
Part $i$ starts at offset $\lfloor iu/f\rfloor$ for $0\le i<f$, so equal brackets always have the same partition.
Test the last position of every part except the last, all in parallel.
Keep the first part whose test succeeds, or the final part if no test succeeds.
Each round preserves $D_j$ and leaves at most $\lceil u/g\rceil$ possibilities.
The sentinel $q$ can occur only at the end of the final part and is never queried.
All $k-1$ searches run in parallel, even if they test some of the same rows.

\myparagraph{Clipping the group arrays}
Group $a$ wins exactly $[D_a,D_{a+1})$.
Before this interval an earlier group wins, and after it a later group wins.
Within the interval, the local winner of group $a$ wins globally.
Thus the parent can write its answer in parallel by clipping each local boundary to the two endpoints as follows.
\begin{equation}
\begin{aligned}
 P[jb] &=D_j &&(0\le j\le k),\\
 P[ab+i]&=\min\{D_{a+1},\max\{D_a,P^{(a)}[i]\}\}
           &&(0\le a<k,\ 1\le i<b).
\end{aligned}
\label{eq:clip}
\end{equation}
If a group wins no rows, all its boundaries coincide.
Each output position has one writer.
This proves \eqref{eq:cuts} by induction, since each recursive call reduces either the row count or the block count.

\myparagraph{Choosing the number of groups and the search fan-out}
For equal group sizes, round the initial block count $K$ up to a power of two $t_0$ by repeating the last \emph{virtual} column.
All copies use the same index, with ties favoring the rightmost copy.
At the end we keep $P[0],\ldots,P[K-1]$ and append $n$, merging the intervals of the copies.

Consider a call with $t=2^p>1$ blocks.
In one refinement round the number of group queries is at most
\[
  \underbrace{(k-1)}_{\text{boundaries}}\,
  \underbrace{(g-1)}_{\text{trials per boundary}}\,
  \underbrace{k}_{\text{groups per trial}}
    < k^2g .
\]
A binary search in $P^{(a)}$ followed by one index query costs $O(L)$ work and $O(\log t+\log(L+1))$ span.
To match the $O(\log g)$ span of the reduction over trials, set $g=kL$ and require $\log t=O(\log k)$.
This gives at most $k^3L$ queries per round. Taking $k$ near $t^{1/3}$ meets the span target with $k^3=O(t)$.

\myparagraph{Choosing the sample spacing}
Setting $s=g$ gives a single round per merge but may require many sample calls, each repeating all $t$ blocks.
To limit every path to $\eta=\max\{1,\tightlog{L}\}$ sample steps, we allow several rounds when $g$ is small.
Since $n<2^L$, dividing the row count by at least $2^{\lceil L/\eta\rceil}$ per step suffices.
Thus we choose
\begin{equation}
    k=2^{\lceil p/3\rceil},\qquad
    g=kL,\qquad
    s=\max\{g,2^{\lceil L/\eta\rceil}\}.
    \label{eq:fanout}
\end{equation}
In \cref{alg:boundaries}, each call computes $k,g,s$ in constant work from its exponent $p$ and the global $L,\eta$.

\begin{algorithm}[htb]
\caption{\textsc{Boundaries} on a view of $q$ rows and $t$ consecutive blocks}
\label{alg:boundaries}
\If{$q=0$}{\Return an array of $t+1$ zeros, initialized in parallel\;}
\If{$t=1$}{\Return $(0,q)$\;}
Compute $k,g,s$ by \eqref{eq:fanout} and set $b\gets t/k$\;
Fork the following $k+1$ calls together and join their results\;
\Indp
$P^{(a)}\gets\textsc{Boundaries}(\text{all rows},\text{group }a)$ for $0\le a<k$\;
$Q\gets\textsc{Boundaries}(\text{rows }s-1,2s-1,\ldots<q,\text{all blocks})$\;
\Indm
$D_0\gets 0$, \quad $D_k\gets q$\;
\ParFor{$j=1,\ldots,k-1$}{
  $z_j\gets Q[jb]$, \quad $J\gets[sz_j,\min\{q,s(z_j+1)-1\}]$\;
  \While{$|J|>1$}{
    $f\gets\min\{g,|J|\}$. Start part $i$ at $\min J+\lfloor i|J|/f\rfloor$ for $0\le i<f$\;
    \ParFor{each part except the last, with final position $x$}{
      Use $P^{(a)}$ and the block indices to query all $k$ groups at $x$ in parallel\;
      Mark the part if the winning group number is at least $j$\;
    }
    $J\gets$ first marked part by parallel reduction, or the last part if none is marked\;
  }
  $D_j\gets$ the sole position in $J$\;
}
Write $P$ in parallel by \eqref{eq:clip} and \Return $P$\;
\end{algorithm}

\subsection{Boundary order, work, and span}

\begin{lemma}[Boundary search]\label{lem:boundaries}
For any fixed table of block keys with consistent tie breaking, each call of \cref{alg:boundaries} returns $0=P[0]\le\cdots\le P[t]=q$, even without total monotonicity.
With the query costs of \cref{thm:index}, the full search uses $O(t_0 L^6)$ work and $O(L)$ span.
For $n>B=L^6$ the work is $O(n)$.
\end{lemma}
\begin{proof}
\myparagraph{Order of the boundaries}
Both base cases satisfy the claim.
Assume that the sample and group calls return ordered arrays with the prescribed endpoints.
Each $z_j=Q[jb]$ lies in $[0,\lfloor q/s\rfloor]$, so its bracket is nonempty.
For $1\le j<j'<k$, we have $z_j\le z_{j'}$, so the brackets coincide or the first lies strictly to the left.

Disjoint brackets stay ordered as they shrink.
Identical brackets yield the same test rows and, by the fixed keys and group arrays, the same reported group at each test.
A group numbered at least $j'$ is also numbered at least $j$.
Thus every part marked for $j'$ is marked for $j$.
Treating the last part as always marked, the search for $j$ selects the same part or an earlier one.
This preserves the invariant and gives $D_j\le D_{j'}$ at termination.
Clipping in \eqref{eq:clip} preserves order within each group and joins neighboring arrays at shared endpoints.
The reported groups themselves need not be monotone across rows.

\myparagraph{Cost of one call}
By \eqref{eq:fanout}, $k^3/t=2^{3\lceil p/3\rceil-p}\in\{1,2,4\}$, so $t\le k^3\le4t$.
Each round makes fewer than $k^3L\le4tL$ group queries, costing $O(tL^2)$ work and $O(\log g)$ span including forks, joins, and reductions.
After $i$ rounds at most $\lceil s/g^i\rceil$ positions remain.
Thus $\lceil\log_g s\rceil$ rounds suffice, taking $O(\log s)$ span since $s\ge g$.
For work we use the looser bound of $L$ rounds, since there are at most $n+1\le 2^L$ positions and $g\ge2$.

Forking and joining the children and writing \eqref{eq:clip} cost $O(t)$ work and $O(\log t)$ span.
Since $\log t=O(\log s)$, each internal call uses $O(tL^3)$ work and $O(\log s)$ span excluding its children.
A terminal call uses $O(t)$ work and $O(\log(t+1))$ span.

\myparagraph{Recursion depth}
Each path consists of sample steps and group steps in some order.
A sample step divides the row count by at least $2^{\lceil L/\eta\rceil}$, rounding down, so at most $\eta$ such steps are possible.
A group step replaces $p=\log t$ by $p-\lceil p/3\rceil=\lfloor2p/3\rfloor$.
Two group steps reduce a positive exponent to less than half its value.
Since $K\le n<2^L$, rounding up gives $\log t_0\le L$.
Thus at most $2\eta$ group steps reduce the exponent to zero.
The depth is at most $3\eta$.

\myparagraph{Work and the choice of block width}
At a call with $t$ blocks, the $k$ group children together contain $t$ blocks.
The sample child contains another $t$.
Thus at depth $i$ the total block count, including all repetitions, is at most $2^i t_0$.
Summing the local costs gives
\[
  W_{\mathrm{total}}=O\!\left(L^3\sum_{i=0}^{3\eta}2^i t_0\right)
    =O(t_0L^3\,2^{3\eta})=O(t_0L^6),
\]
where $2^\eta\le 2L$.
One factor of $L^3$ bounds the work per occurrence of a block. The other bounds how often each block occurs in the recursion.
With $B=L^6$ and $n>B$, we have $t_0<2\lceil n/B\rceil=O(n/B)$, giving $O(n)$ work.

\myparagraph{Span}
At each internal node a dependency path passes through at most one child.
It therefore suffices to sum the local spans along any root-to-leaf path.
Charge each parent's $O(\log s)$ span to the step to its child.
For a sample step leaving $q'=\lfloor q/s\rfloor>0$ rows, $\log s\le\log q-\log q'$.
The sum over these steps is at most $\log n$, since group steps preserve the row count.
A final step to zero rows and the terminal call cost at most $O(L)$ more.

A group step divides the block count by $k$, and sample steps preserve it.
The sum of $\log k$ over all group steps is therefore at most $\log t_0$.
By \eqref{eq:fanout}, $\log s\le\log k+\log L+\lceil L/\eta\rceil$.
There are at most $2\eta$ group steps, so
\[
  \sum_{\text{group steps}}\log s
  \le \log t_0+2\eta\bigl(\log L+\lceil L/\eta\rceil\bigr)=O(L).
\]
Together the two kinds of steps give $O(L)$ span.

\myparagraph{Disjoint storage}
A call at depth $i$ can reserve
$c_0\,tL^3(2^{3\eta-i+1}-1)$ words for its entire subtree, for a sufficiently large constant $c_0$.
Since the child block counts sum to at most $2t$, the children's reservations leave at least $c_0\,tL^3$ words locally.
The group children have equal sizes, so their offsets follow by arithmetic, with the sample child placed last.
The root reservation is $O(n)$ when $n>B$.
\end{proof}
\FloatBarrier

\subsection{Computing row minima within the winning blocks}
\label{sec:optimal}

The boundary array $P$ assigns rows $[P[j],P[j+1])$ to block $C_j$.
A block can win all $n$ rows, in which case one call to basic search would again give only an $O(\log^2 n)$ span bound.
We split each nonempty interval into batches of $B$ rows, with a possibly shorter last batch.
Each batch now has at most $B$ rows and $B$ columns.
We run \cref{alg:basic} on these batches concurrently, with no further index queries.

\begin{algorithm}[htb]
\caption{\textsc{OptimalSearch}$(M)$}
\label{alg:optimal}
\In{A fully defined convex totally monotone matrix with $r$ rows and $c$ columns.}
\Out{The minimum value and the rightmost minimizing column on every original row.}
$n\gets\max\{r,c\}$, \quad $L\gets\tightlog{n+1}$, \quad $B\gets L^6$\;
Use virtual copies of the last row or column to obtain an $n\times n$ view\;
\eIf{$n\le B$}{
  Run basic search on the whole view\;
}{
  Partition the columns into $K=\lceil n/B\rceil$ consecutive blocks of width at most $B$\;
  \ParFor{each block $C_j$}{
    Build the index of \cref{thm:index} on all $n$ rows and the columns in $C_j$\;
  }
  Pad the list to $t_0=2^{\tightlog{K}}$ blocks by repeating the last block\;
  $P\gets\textsc{Boundaries}(\text{all rows},\text{padded block list})$\;
  Keep $P[0],\ldots,P[K-1]$ and set $P[K]\gets n$\;
  \ParFor{$j=0,\ldots,K-1$}{
    \ParFor{each batch of at most $B$ consecutive rows in $[P[j],P[j+1])$}{
      Run basic search on this batch using the columns of $C_j$\;
    }
  }
}
\Return the first $r$ answers, mapping any repeated column to $c-1$\;
\end{algorithm}

\begin{proof}[Proof of \cref{thm:main}]
Computing the global parameters takes $O(L)$ work and span.
If $n\le B$, basic search is correct by \cref{thm:basic} and takes $O(n)$ work and $O(\log^2(B+1))=O(\log^2(L+1))=O(L)$ span.

Suppose $n>B$.
By \cref{thm:index}, every virtual entry queried by \cref{alg:boundaries} is exact.
By \cref{lem:virtual} and the induction in \cref{sec:merge}, each row is assigned to the block containing its rightmost minimum.
Thus basic search within these blocks recovers all winners, and the batches write to disjoint row ranges.

Building the indices in parallel costs $O(n)$ work and $O(L)$ span including forks and joins, since the block widths sum to $n$.
\Cref{lem:boundaries} gives the same bounds for the boundary search.

Let $f_j=P[j+1]-P[j]$.
The recovery step uses the columns of $C_j$ in $\lceil f_j/B\rceil$ batches.
By \cref{thm:basic} their combined work is
\[
   O\!\left(f_j+|C_j|\lceil f_j/B\rceil\right)=O(f_j+|C_j|)
\]
because $|C_j|\le B$.
Summing gives $O(n)$ work because $\sum_j f_j=\sum_j|C_j|=n$.
Each batch costs $O(\log^2(B+1))=O(L)$ span.
Forking and joining all batches adds $O(\log n)$ span.

Finally, mapping the first $r$ answers back to original column numbers takes $O(r)$ work and $O(\log(r+1))$ span.
Since $n\le N=r+c\le 2n$, \cref{alg:optimal} uses $O(N)$ work and $O(\log N)$ span.
Column reversal as in \cref{sec:witness} gives the concave case with leftmost ties.
Both bounds match \cref{prop:lower}.
\end{proof}
\FloatBarrier

\subsection{Simulation on a CREW PRAM}
\label{sec:crew}

We schedule the dynamically created tasks of \cref{thm:main} on a fixed set of processors.

\begin{corollary}\label{cor:crew}
Under the hypotheses of \cref{thm:main}, a deterministic CREW PRAM algorithm finds all row winners in $O(\log^2 N)$ time with $O(N)$ processor-time product.
\end{corollary}
\begin{proof}
Let $W$ and $S$ be the work and span of the binary fork-join computation.
Its control graph has one vertex per instruction, including forks and joins.
An instruction is ready when all its control predecessors have finished.
Parallel branches write to disjoint locations and use each other's results only after joining.
Thus ready instructions can run in any order.

\myparagraph{Scheduling in batches}
Let $P$ denote the processor count, with $1\le P\le N$.
Updating the set of ready instructions requires a prefix sum over the processors.
To amortize its $O(\log(P+1))=O(L)$ time, we schedule up to $PL$ instructions per batch, with $L=\tightlog{n+1}$ as before.
Keep a packed stack of ready instructions, initially just the first instruction.
When its size is $q>0$, pop the last $\min\{q,PL\}$ records.
Each processor executes a consecutive piece of at most $L$ records sequentially.
Newly ready instructions wait for the next batch.

\myparagraph{Recording successors with exclusive writes}
An ordinary instruction has at most one successor, and a fork starts two children.
At a fork, reserve two empty completion slots for its join, using the batch number and the fork's position in the batch as a unique address.
A finishing child writes the batch number into its own slot.
After all these writes, each finishing child inspects its sibling's slot.
If that slot is empty, the join must wait.
Otherwise the child finishing in the later batch schedules the join.
If both finish in the same batch, only the left child schedules it.
This schedules each join exactly once, with exclusive writes.

Each processor produces $O(L)$ successor records of constant size, each with a pointer to local state.
A prefix sum of the $P$ local counts assigns disjoint stack ranges to the successor lists and gives the new stack size.
With the scan and the parallel writes, a batch takes $O(L+\log(P+1))=O(L)$ time.

\myparagraph{Counting batches}
Each full batch completes $PL$ instructions, so there are at most $W/(PL)$ full batches.
Every shorter batch executes \emph{all} sources of the remaining control graph.
Removing all sources decreases its longest path by at least one vertex.
There are at most $S$ such batches, each costing $O(L)$ time even with few ready instructions.
The running time $T$ and processor-time product satisfy
\[
    T=O\!\left(\frac{W}{P}+LS\right),
    \qquad
    PT=O(W+PLS).
\]
By \cref{thm:main}, $W=O(N)$ and $S=O(L)$.
Choosing $P=\lceil N/L^2\rceil$ gives $T=O(L^2)$ and $PT=O(N+L^2)=O(N)$.
\end{proof}

\FloatBarrier

\clearpage
\section{Applications}\label{sec:applications}

In our first application, computing the value of state $j$ makes column $j$ available to later states.
We show how to discover rectangles on which \cref{thm:main} applies, then consider static matrix products, geometry, and graph problems.
Exact arithmetic and comparisons on scores cost constant time, with graph queries charged separately.

\subsection{Convex generalized least-weight subsequence}\label{sec:glws}

Given $D_0$ and functions $f,w$, compute the value $D_i$ and rightmost predecessor $\pi_i$ for $1\le i\le n$.
Rows represent targets and columns represent sources in the recurrence
\begin{equation}
 A(i,j)=f(D_j,j)+w(j,i),\qquad
 D_i=\min_{0\le j<i}A(i,j),\qquad
 \pi_i=\max\{j:0\le j<i,\ A(i,j)=D_i\}.
 \label{eq:glws}
\end{equation}
Both functions take constant time per scalar query and depend only on their arguments.
We may query $f$ on provisional values.
Convexity requires only that the \emph{final} scores satisfy, for $0\le a<b<c<d\le n$,
\begin{equation}
 A(c,b)\le A(c,a)\quad\Longrightarrow\quad A(d,b)\le A(d,a).
 \label{eq:glwstm}
\end{equation}
It suffices that $w$ satisfy the Monge inequality
$w(a,c)+w(b,d)\le w(a,d)+w(b,c)$, since the column offsets $f(D_j,j)$ cancel.

In the predecessor tree rooted at $0$, set $d_0=0$, $d_i=1+d_{\pi_i}$, and $k=d_n$.
By \eqref{eq:glwstm} the predecessors are nondecreasing, so induction gives nondecreasing depths.
Thus $k$ is the height, and each layer $P_r=\{i:d_i=r\}$ is an interval.
For unique winners, $k$ agrees with the depth parameter of Ding, Gu, and Sun~\cite[Theorem~4.3]{cordon}.
Their Cordon algorithm uses $O(n\log n)$ work and $O(k\log^2 n)$ span.
With ties our bounds use the tree in \eqref{eq:glws}.

\begin{theorem}[Convex GLWS]\label{thm:glws}
A deterministic binary fork-join algorithm computes all values and rightmost predecessors in $O(n)$ work and $O(k\log(1+n/k))$ span without knowing $k$ or the layers in advance.
For each $1\le k\le n$ this span is worst-case optimal among deterministic linear-work algorithms in the strict binary fork-join model with scalar black-box access to $f$.
The lower bound holds even with public layer boundaries, strictly Monge weights, and unique winners.
For $k\ge2$ it holds even for computing $D_n$ alone.
\end{theorem}

\myparagraph{If the layers were known}
Each state in $P_r$ for $r>0$ has its parent in $P_{r-1}$.
Once $P_{r-1}$ is complete, \cref{thm:main} solves $P_r$ by searching rows $P_r$ on columns $P_{r-1}$.
For $h_r=|P_r|$, this call costs $O(h_{r-1}+h_r)$ work and $O(\log(h_{r-1}+h_r))$ span.
Each layer appears at most twice, giving $O(n)$ work.
Since $h_0=1$ and $\sum_{r=1}^k h_r=n$, concavity bounds the total span by
\[
 O\left(\sum_{r=1}^k\log(1+h_r)\right)
 = O\bigl(k\log(1+n/k)\bigr).
\]

\myparagraph{Finding the next layer}
After completing layer $P$, let $y$ be the first row \emph{after} the next layer, or $n+1$ if that layer is the last.
Try a window of $t$ rows immediately after $P$.
Compute $X_i=\min_{j\in P} A(i,j)$ for each row in it.
A source $j$ in the window \emph{hits} a later row $i$ if $f(X_j,j)+w(j,i)\le X_i$.
Ties count because $j$ is later than every source in $P$.
Before $y$ we have $X_i=D_i$, so a hit would contradict $\pi_i\in P$.
If the window reaches $y$, then $X_{\pi_y}=D_{\pi_y}$, and \eqref{eq:glwstm} makes $\pi_y$ hit every row from $y$ onward.

If the last row has no hit, extend the window unless it already ends at $n$.
Otherwise split it into blocks of $\lceil\sqrt t\rceil$ rows.
Each block tests its sources directly against its own endpoint and uses one matrix search for all later endpoints.
The first endpoint with a hit identifies the block containing $y$.
A block with inexact sources may violate total monotonicity, but its search reports only to endpoints beyond the block containing $y$.
We test the preceding blocks' sources against the identified block and recurse once on at most $\lceil\sqrt t\rceil$ rows.
The schedule in \cref{app:glwsbudget} uses at most $2k$ windows of total length $O(n)$, so the same concavity argument applies.
Using \cref{thm:basic} instead gives the same work and $O(k\log^2(1+n/k))$ span.

\myparagraph{Scope of the lower bound}
\Cref{app:glws} proves both bounds.
The lower bound encodes a sequence of minima in $f$. Each minimum determines the arguments needed in the next layer.
The algorithm may guess arguments and repeat probes. We require one initial task, control dependencies ordering all conflicting accesses, and no free preprocessing of $f$.
The proof does not apply to ordinary LWS with the fixed update $f(x,j)=x$.

\subsection{Min-plus products, convolution, and interval constraints}\label{sec:appproduct}

We now turn to static matrices.
An $r\times p$ matrix $M$ is \emph{Monge} if
$M(i,a)+M(i',b)\le M(i,b)+M(i',a)$ for $i<i'$ and $a<b$.
Given any vector $x$ of length $p$, adding $x_a$ to column $a$ preserves this inequality, which implies \eqref{eq:tm}.
Thus \cref{thm:main} computes the min-plus product $y_i=\min_a\{M(i,a)+x_a\}$ in $O(r+p)$ work and $O(\log(r+p))$ span.
The Monge assumption matters because total monotonicity alone need not survive column offsets.

\begin{corollary}[One Monge factor]\label{cor:minplus}
For an $r\times p$ Monge matrix $M$ and an arbitrary $p\times c$ matrix $B$ of finite scores, we can compute the min-plus product
\[
      (M\otimes B)(i,j)=\min_{0\le a<p}\{M(i,a)+B(a,j)\}
\]
and its minimizing indices in $O(c(r+p))$ work and $O(\log(r+p+c))$ span.
For square matrices of order $n$, either factor may be Monge, and the bounds are $O(n^2)$ work and $O(\log n)$ span.
\end{corollary}
\begin{proof}
Following Aggarwal et al.~\cite[Lemma~4.2]{akps}, apply the vector search to all $c$ columns of $B$ in parallel.
Forking and joining these calls costs $O(c)$ work and $O(\log(c+1))$ span.
If $B$ is Monge, apply the same argument to $(M\otimes B)^\top=B^\top\otimes M^\top$, since $B^\top$ is Monge too.
For square matrices, writing the $n^2$ outputs gives matching lower bounds by the fan-out argument of \cref{prop:lower}.
\end{proof}

\myparagraph{Completing matrices with interval constraints}
In the next three applications, the legal columns form an interval $[\lambda_i,\rho_i]$ on row $i$.
Assume these intervals are nonempty, both endpoints are nondecreasing, and \eqref{eq:tm} holds whenever all four entries are legal.
Rank the legal entries first by their usual keys, then the columns left of the interval in decreasing order, and finally those to its right in increasing order.

To see why this completion works, suppose $a<b$ and $b$ beats $a$ on row $i$.
Then $b\le\rho_i\le\rho_{i'}$ for every $i'>i$.
If $a<\lambda_{i'}$, then $b$ still wins, either as a legal column or as the closer of two columns to the left.
Otherwise both columns are legal on both rows, so \eqref{eq:tm} applies.
The completed rectangle thus has the same winners and takes constant time per comparison given the endpoints.

\myparagraph{Convolution with a convex sequence}
For sequences $a,b$ of lengths $p,q$, compute $z_t=\min_j\{a_j+b_{t-j}\}$ for $0\le t\le p+q-2$.
Row $t$ has legal columns $[\max(0,t-q+1),\min(t,p-1)]$.
If the successive differences of $b$ are nondecreasing, then for $j<j'$ the difference $b_{t-j}-b_{t-j'}$ is nondecreasing in $t$.
Indeed, it sums $j'-j$ successive differences whose indices shift to the right with $t$.
Hence column $j'$, once preferred, stays preferred on common legal rows.
Completion and \cref{thm:main} give $O(p+q)$ work and $O(\log(p+q))$ span, including minimizing indices.

Negating scores gives max-plus convolution with a concave sequence, used in knapsack algorithms~\cite[Lemma~9]{axiotis}.
For items of a common positive integer weight $w$, let $P_j$ be the total profit of the $j$ most profitable items, with $P_0=0$.
These prefix sums form a concave sequence.
Given $P$ and the previous values $F[0..T]$, update each capacity $t$ by
$F'[t]=\max_j(F[t-jw]+P_j)$ over feasible $j$.
Each residue modulo $w$ gives one convolution.
For a residue containing $d$ capacities, only the first $d$ terms of $P$ can contribute.
These lengths sum to $T+1$, so processing all nonempty residues in parallel takes $O(T+1)$ work and $O(\log(T+2))$ span.

\myparagraph{Exact one-dimensional clustering}
For sorted points $x_0\le\cdots\le x_{n-1}$, let $C(j,i)$ be the sum of squared distances of $x_j,\ldots,x_{i-1}$ from their mean.
Prefix sums of $x_a$ and $x_a^2$ give constant-time access to $C$.
Let $F_t(i)$ be the minimum cost of partitioning the first $i$ points into $t$ nonempty clusters.
The one-dimensional $k$-means recurrence~\cite[Section~2]{cluster} has $F_1(i)=C(0,i)$ and
\[
       F_t(i)=\min_{t-1\le j<i}\{F_{t-1}(j)+C(j,i)\},\qquad 2\le t\le k,\quad t\le i\le n .
\]
The interval costs are Monge~\cite{cluster}.
Each stage adds the known column offsets $F_{t-1}(j)$ and restricts row $i$ to $[t-1,i-1]$.
Completion and \cref{thm:main} give all costs and split points in $O(kn)$ work and $O(k\log(1+n))$ span, excluding sorting.

\myparagraph{Farthest vertices of a convex polygon}
For vertices $p_0,\ldots,p_{n-1}$ in boundary order, unroll the boundary by setting $p_j=p_{j\bmod n}$ for $n\le j\le 2n-2$.
On row $i$ minimize $-\|p_i-p_j\|$ over $i<j<i+n$ as in Aggarwal et al.~\cite[Section~2]{smawk}.
For $i<i'$ and common legal columns $j<j'$, the four indices occur in order $i,i',j,j'$.
The segments $p_ip_j$ and $p_{i'}p_{j'}$ intersect.
By the triangle inequality at the intersection, their combined length is at least $\|p_i-p_{j'}\|+\|p_{i'}-p_j\|$.
Negating gives the Monge inequality.
Completion, row search, and a final maximum give one farthest vertex per row and the diameter in $O(n)$ work and $O(\log n)$ span.

\subsection{Matrix-chain ordering and minimum cuts}\label{sec:appreductions}

\myparagraph{Optimal parenthesization on a CREW PRAM}
Bradford, Rawlins, and Shannon~\cite[Corollary~3 and p.~488]{brs} reduce a merge in their matrix-chain ordering algorithm to totally monotone searches.
In their cost matrix $M$, row $i$ represents a straight unit path in the outer band and column $j$ a possible transition from the inner band.
Their monotonicity condition propagates a \emph{strict} win by a later column.
Using the lexicographic key $(M(i,j),j)$ makes \eqref{eq:tm} hold, since the later column wins precisely when its cost is strictly smaller.

For a chain of $n$ matrices, their analysis gives $O(n\log^{3/2} n)$ work with the search of Bradford, Fleischer, and Smid~\cite{bfs}.
Replacing that search by \cref{cor:crew} makes the processor-time product of each search linear in the sum of its dimensions.
Under the same accounting, this gives $O(n\log n)$ work and polylogarithmic CREW time for the entire chain, matching the sequential work of Hu and Shing~\cite{hushing}.

\myparagraph{Searching pairs of tree paths}
In the minimum-cut algorithm of L\'opez-Mart\'inez, Mukhopadhyay, and Nanongkai~\cite[Lemmas~4.9 and 4.17]{lmn}, two distinct paths in a spanning tree give two lists of candidate edges.
Use one list for rows and one for columns.
Each entry is the weight of the cut crossing exactly the two indicated tree edges.
Orienting the lists appropriately gives a full Monge rectangle.

Let $\ell$ be the combined length of the two lists.
Apply \cref{thm:main} and take the least row minimum.
This replaces the randomized search of Raman and Vishkin~\cite{raman} with a deterministic search taking $O(\ell)$ probes and $O(\log(1+\ell))$ span at unit probe cost.
Over all path pairs, $\sum\ell=O(n\log n)$, and the query structure in~\cite{lmn} answers each probe in $O(\log^2 n)$ work and $O(\log n)$ depth.
Given the lists and this structure, searching all path pairs in parallel therefore takes $O(n\log^3 n)$ work and $O(\log^2 n)$ depth.
Other steps of the global minimum-cut algorithm still use randomness.

\myparagraph{Counting rounds of cut queries}
Now a query specifies a vertex subset and returns the weight of its cut.
Local computation is free, and we must specify all queries in a round before receiving their answers.
\begin{corollary}\label{cor:cutrounds}
Given a tree $T$ on the vertices of an unknown nonnegatively weighted undirected graph on $n\ge2$ vertices, a minimum cut among those crossing at most two edges of $T$ can be found deterministically in $O(n\log n)$ cut queries and $O(\log n)$ adaptive rounds.
\end{corollary}
\begin{proof}
Root $T$ and let $A_e$ be the vertex set of the subtree below edge $e$.
Query all single-edge cuts $A_e$ in one round.
For distinct edges $e,f$, the symmetric difference $A_e\mathbin{\triangle} A_f$ defines the cut crossing exactly these two tree edges.
Thus each matrix entry costs one query.

To select the pairs to search, use Lee's reduction~\cite[Theorem~19 and Section~12]{leecuts}.
For each edge, Lee's Lemma~45 finds two endpoints that delimit the search.
Each endpoint takes two binary searches with a constant number of cut queries per test.
Running these searches concurrently across edges takes $O(n\log n)$ queries and $O(\log n)$ rounds.
The endpoints and the tree determine the full Monge rectangles for pairs of distinct heavy paths.
For pairs on a single heavy path, Lee splits that path recursively into two balanced subpaths.
All splits depend only on the tree, so we can prepare the rectangles at every recursion depth simultaneously.

The sum of the dimensions of all rectangles is $O(n\log n)$ by equations~(73)--(74) of~\cite{leecuts}.
Run \cref{thm:main} on them in parallel, issuing all probes at the same control depth in one round.
Linear work bounds the number of queries by $O(n\log n)$, and logarithmic span gives $O(\log n)$ rounds.
Taking the least of the returned values and the single-edge cut weights needs no further queries.
\end{proof}

\FloatBarrier
\section*{Acknowledgments}
The author used generative AI tools, including OpenAI Codex, extensively to explore algorithm designs, develop proofs, write verification code, and draft and revise the manuscript and figures.
\bibliography{local}

\begin{thebibliography}{10}

\bibitem{smawk}
Alok Aggarwal, Maria~M. Klawe, Shlomo Moran, Peter Shor, and Robert Wilber.
\newblock Geometric applications of a matrix-searching algorithm.
\newblock {\em Algorithmica}, 2(1--4):195--208, 1987.
\newblock \href {https://doi.org/10.1007/BF01840359}
  {\path{doi:10.1007/BF01840359}}.

\bibitem{akps}
Alok Aggarwal, Dina Kravets, James~K. Park, and Sandeep Sen.
\newblock Parallel searching in generalized {Monge} arrays.
\newblock {\em Algorithmica}, 19(3):291--317, 1997.
\newblock \href {https://doi.org/10.1007/PL00009175}
  {\path{doi:10.1007/PL00009175}}.

\bibitem{tradeoff}
Alok Aggarwal and James Park.
\newblock Notes on searching in multidimensional monotone arrays.
\newblock In {\em Proceedings of the 29th Annual Symposium on Foundations of
  Computer Science ({FOCS})}, pages 497--512. IEEE Computer Society, 1988.
\newblock \href {https://doi.org/10.1109/SFCS.1988.21966}
  {\path{doi:10.1109/SFCS.1988.21966}}.

\bibitem{atallah}
Mikhail~J. Atallah and S.~Rao Kosaraju.
\newblock An efficient parallel algorithm for the row minima of a totally
  monotone matrix.
\newblock {\em Journal of Algorithms}, 13(3):394--413, 1992.
\newblock \href {https://doi.org/10.1016/0196-6774(92)90046-F}
  {\path{doi:10.1016/0196-6774(92)90046-F}}.

\bibitem{axiotis}
Kyriakos Axiotis and Christos Tzamos.
\newblock Capacitated dynamic programming: Faster knapsack and graph
  algorithms.
\newblock In {\em 46th International Colloquium on Automata, Languages, and
  Programming ({ICALP} 2019)}, volume 132 of {\em Leibniz International
  Proceedings in Informatics ({LIPIcs})}, pages 19:1--19:13. Schloss Dagstuhl
  -- Leibniz-Zentrum f{\"u}r Informatik, 2019.
\newblock \href {https://doi.org/10.4230/LIPIcs.ICALP.2019.19}
  {\path{doi:10.4230/LIPIcs.ICALP.2019.19}}.

\bibitem{bfs}
Phillip~G. Bradford, Rudolf Fleischer, and Michiel Smid.
\newblock More efficient parallel totally monotone matrix searching.
\newblock {\em Journal of Algorithms}, 23(2):386--400, 1997.
\newblock \href {https://doi.org/10.1006/jagm.1996.0824}
  {\path{doi:10.1006/jagm.1996.0824}}.

\bibitem{brs}
Phillip~G. Bradford, Gregory J.~E. Rawlins, and Gregory~E. Shannon.
\newblock Efficient matrix chain ordering in polylog time.
\newblock {\em SIAM Journal on Computing}, 27(2):466--490, 1998.
\newblock \href {https://doi.org/10.1137/S0097539794270698}
  {\path{doi:10.1137/S0097539794270698}}.

\bibitem{chan}
Timothy~M. Chan.
\newblock ({N}ear-){L}inear-{T}ime randomized algorithms for row minima in
  {Monge} partial matrices and related problems.
\newblock In {\em Proceedings of the 2021 {ACM-SIAM} Symposium on Discrete
  Algorithms ({SODA})}, pages 1465--1482. Society for Industrial and Applied
  Mathematics, 2021.
\newblock \href {https://doi.org/10.1137/1.9781611976465.88}
  {\path{doi:10.1137/1.9781611976465.88}}.

\bibitem{spms}
Richard Cole and Vijaya Ramachandran.
\newblock Resource oblivious sorting on multicores.
\newblock {\em ACM Transactions on Parallel Computing}, 3(4):23:1--23:31, 2017.
\newblock \href {https://doi.org/10.1145/3040221} {\path{doi:10.1145/3040221}}.

\bibitem{cordon}
Xiangyun Ding, Yan Gu, and Yihan Sun.
\newblock Parallel and (nearly) work-efficient dynamic programming.
\newblock In {\em Proceedings of the 36th {ACM} Symposium on Parallelism in
  Algorithms and Architectures ({SPAA})}, pages 219--232. Association for
  Computing Machinery, 2024.
\newblock \href {https://doi.org/10.1145/3626183.3659958}
  {\path{doi:10.1145/3626183.3659958}}.

\bibitem{frpu}
Uriel Feige, Prabhakar Raghavan, David Peleg, and Eli Upfal.
\newblock Computing with noisy information.
\newblock {\em SIAM Journal on Computing}, 23(5):1001--1018, 1994.
\newblock \href {https://doi.org/10.1137/S0097539791195877}
  {\path{doi:10.1137/S0097539791195877}}.

\bibitem{galilpark}
Zvi Galil and Kunsoo Park.
\newblock Dynamic programming with convexity, concavity and sparsity.
\newblock {\em Theoretical Computer Science}, 92(1):49--76, 1992.
\newblock See also Section~3, p.~3 of the
  \href{https://www.cs.columbia.edu/~library/TR-repository/reports/reports-1990/cucs-066-90.ps.gz}{Columbia
  technical report {CUCS-066-90}} (1990).
\newblock \href {https://doi.org/10.1016/0304-3975(92)90135-3}
  {\path{doi:10.1016/0304-3975(92)90135-3}}.

\bibitem{cluster}
Allan Gr{\o}nlund, Kasper~Green Larsen, Alexander Mathiasen, Jesper~Sindahl
  Nielsen, Stefan Schneider, and Mingzhou Song.
\newblock Fast exact {$k$}-means, {$k$}-medians and {Bregman} divergence
  clustering in {1D}, 2018.
\newblock arXiv:1701.07204v4.
\newblock URL: \url{https://arxiv.org/abs/1701.07204v4}.

\bibitem{hushing}
T.~C. Hu and M.~T. Shing.
\newblock Computation of matrix chain products. part {II}.
\newblock {\em SIAM Journal on Computing}, 13(2):228--251, 1984.
\newblock \href {https://doi.org/10.1137/0213017} {\path{doi:10.1137/0213017}}.

\bibitem{karpkleinberg}
Richard~M. Karp and Robert Kleinberg.
\newblock Noisy binary search and its applications.
\newblock In {\em Proceedings of the Eighteenth Annual {ACM-SIAM} Symposium on
  Discrete Algorithms ({SODA})}, pages 881--890. Society for Industrial and
  Applied Mathematics, 2007.
\newblock URL: \url{https://www.cs.cornell.edu/~rdk/papers/karpr2.pdf}.

\bibitem{leecuts}
Troy Lee.
\newblock Finding and certifying weighted minimum cuts with cut queries, 2026.
\newblock arXiv:2611.03107v2.
\newblock URL: \url{https://arxiv.org/abs/2611.03107v2}.

\bibitem{lmn}
Andr{\'e}s L{\'o}pez-Mart{\'i}nez, Sagnik Mukhopadhyay, and Danupon Nanongkai.
\newblock Work-optimal parallel minimum cuts for non-sparse graphs.
\newblock In {\em Proceedings of the 33rd {ACM} Symposium on Parallelism in
  Algorithms and Architectures ({SPAA})}, pages 351--361. Association for
  Computing Machinery, 2021.
\newblock Lemma numbers refer to the
  \href{https://arxiv.org/abs/2102.06565v2}{full version}.
\newblock \href {https://doi.org/10.1145/3409964.3461806}
  {\path{doi:10.1145/3409964.3461806}}.

\bibitem{cdf}
Princewill Okoroafor, Vaishnavi Gupta, Robert Kleinberg, and Eleanor Goh.
\newblock Non-stochastic {CDF} estimation using threshold queries.
\newblock In {\em Proceedings of the 2023 Annual {ACM-SIAM} Symposium on
  Discrete Algorithms ({SODA})}, pages 3551--3572. Society for Industrial and
  Applied Mathematics, 2023.
\newblock \href {https://doi.org/10.1137/1.9781611977554.ch135}
  {\path{doi:10.1137/1.9781611977554.ch135}}.

\bibitem{raman}
Rajeev Raman and Uzi Vishkin.
\newblock Optimal randomized parallel algorithms for computing the row maxima
  of a totally monotone matrix.
\newblock In {\em Proceedings of the Fifth Annual {ACM-SIAM} Symposium on
  Discrete Algorithms ({SODA})}, pages 613--621. Society for Industrial and
  Applied Mathematics, 1994.
\newblock URL: \url{https://dl.acm.org/citation.cfm?id=314464.314661}.

\end{thebibliography}
\clearpage
\appendix
\section{Additional Results on Approximate Medians}
\label{sec:discussion}

\subsection{Relation to noisy binary search}

The walk in \cref{alg:walk} uses a backtracking rule from noisy binary search.
Feige, Raghavan, Peleg, and Upfal~\cite[Section~3, pp.~1011--1012]{frpu} test interval endpoints to decide whether to move up the tree, then use a midpoint test to choose a child if the target appears to be inside.
Their analysis tracks progress toward a fixed target under noisy comparisons.
Karp and Kleinberg~\cite[Section~5]{karpkleinberg} use similar tests to locate a transition in an ordered sequence of coin biases.

In our setting every comparison is exact, but the target can change at every step.
Even a walk that never reaches a leaf can find an approximate median, as in \cref{sec:median-selection}.
The proof of \cref{lem:sep} uses subtree visits to count targets inside and outside the stopping interval.
We next show how the same walk gives information about the entire distribution of targets.

\subsection{Estimating the empirical distribution of thresholds}

\myparagraph{From a walk to a distribution estimate}
Let $F(i)=|\setof{j}{\tau_j\le i}|/b$ be the empirical cumulative distribution function (CDF).
After step $j$, the answers for that pair restrict $\tau_j$ to an interval $[L_j,U_j]$.
On a descent this is the chosen child's interval.
On an upward step it is the part of $[0,R]$ strictly to the left or right of the current interval, as indicated by the endpoint tests.
Staying at a leaf fixes $\tau_j$ exactly.

A threshold certainly contributes to $F(i)$ if $U_j\le i$ and possibly contributes if $L_j\le i$.
Hence
\[
 F_-(i)=\frac{|\setof{j}{U_j\le i}|}{b}
 \ \le\ F(i)\ \le\
 \frac{|\setof{j}{L_j\le i}|}{b}=F_+(i).
\]
Fix $0\le i<R$.
The gap $F_+(i)-F_-(i)$ equals $z/b$, where $z$ counts steps with $L_j\le i<U_j$.
On each such step, $i+1$ is a possible target, so the walk moves one edge closer to leaf $i+1$.
A descent enters a subtree containing that leaf, and an upward step leaves a subtree excluding it.
A stay cannot occur because the target is still ambiguous.

The initial distance to leaf $i+1$ is at most $H$.
Each of the other $b-z$ steps increases the distance by at most one.
The final distance is nonnegative, giving
\[
 0\le H+(b-z)-z,\qquad
 F_+(i)-F_-(i)=\frac{z}{b}\le\frac{b+H}{2b}.
\]
This holds simultaneously for all $i$, including $R$ where both bounds equal one.
With $b=8H$, the midpoint $(F_-+F_+)/2$ estimates $F$ uniformly to within $9/32$.

\myparagraph{From a distribution estimate to an approximate median}
Conversely, for $b$ at least a sufficiently large multiple of $\log(R+1)$, Okoroafor, Gupta, Kleinberg, and Goh~\cite[Theorem~4.1]{cdf} give a deterministic estimate $\widehat F$ with uniform error at most $1/4$ using a constant number of threshold queries per item.
Set $\widehat F(-1)=0$ and $\widehat F(R)=1$.
Choose the smallest $s\in[0,R]$ such that $\widehat F(s)\ge1/2$.

To recover the witnesses, define $[L_j,U_j]$ using this estimator's queries.
Replacing every threshold by its upper endpoint preserves all answers and gives the CDF $F_-$.
Replacing every threshold by its lower endpoint also preserves all answers and gives $F_+$.
The estimator is deterministic, so the same $\widehat F$ must be accurate for both inputs.
It follows that
\[
     F_-(s)\ge\widehat F(s)-1/4\ge1/4,\qquad
     F_+(s-1)\le\widehat F(s-1)+1/4<3/4 .
\]
Thus at least $b/4$ indices have $U_j\le s$ and at least $b/4$ have $L_j\ge s$.
These two sets certify the rank inequalities for $s$.
The query count alone leaves open the work of choosing the queries and extracting the lists.
\Cref{lem:sep} bounds this total work by $O(b)$ for the tree walk.
\FloatBarrier

\clearpage
\section{Proof of the Convex GLWS Bounds}\label{app:glws}

We first show how to recover the upper bound of \cref{sec:glws} without knowing the layers.
The matching lower bound holds even with all boundaries given in advance.

\subsection{Testing for a layer boundary}\label{app:glwsupper}

\myparagraph{Why each layer is an interval}
Suppose $i<i'$ but $\pi_{i'}<\pi_i$.
Both predecessors are legal on row $i$, where $\pi_i$ beats or ties $\pi_{i'}$.
By \eqref{eq:glwstm} the comparison persists at $i'$, contradicting the choice of the rightmost minimizer there.
Hence the predecessors are nondecreasing.
The depths start at $d_0=0$ and $d_1=1$.
If they are nondecreasing through $i$, then $\pi_i\le\pi_{i+1}\le i$ gives
\[
        d_i=1+d_{\pi_i}\le 1+d_{\pi_{i+1}}=d_{i+1}\le 1+d_i .
\]
Thus the depth increases by at most one at each step.
Every $P_r=\{i:d_i=r\}$, $0\le r\le k$, is a nonempty interval.
For $r>0$, the parents of states in $P_r$ all belong to $P_{r-1}$.

\myparagraph{A window of provisional values}
Let $P$ be the last completed layer, initially $\{0\}$, and let $m=\max P<n$.
Write the next layer as $[m+1,y-1]$.
We seek the first state $y$ of the layer \emph{after} it, using $y=n+1$ if there is no such state.
Thus $m+2\le y\le n+1$.

Choose a window $[m+1,z]$ with $m<z\le n$.
All states in $P$ are final, so one static search on rows $[m+1,z]$ and columns $P$ gives
\[
        X_i=\min_{j\in P} A(i,j),\qquad
        p_i=\max\{j\in P:A(i,j)=X_i\},\qquad m<i\le z .
\]
For $i<y$ in the window, $\pi_i\in P$ and $(X_i,p_i)=(D_i,\pi_i)$.
For $i\ge y$ we have no such guarantee.
To test a source $j$ inside the window against $P$, define
\begin{equation}
       B(i,j)=f(X_j,j)+w(j,i),\qquad
       \operatorname{Hit}(j,i)=[B(i,j)\le X_i],\qquad m<j<i\le z .
       \label{eq:glwshit}
\end{equation}
We say that $j$ \emph{hits} $i$ if $\operatorname{Hit}(j,i)$ is true.
Ties count because $j$ lies to the right of every column in $P$.

\begin{lemma}[Endpoint test]\label{lem:glws-end}
A row $i$ in the window has a hit if and only if $i\ge y$.
If $y\le z$, the single source $\pi_y$ hits every row in $[y,z]$.
\end{lemma}
\begin{proof}
If $i<y$, all earlier sources in the window have exact values.
A hit would put the rightmost parent of $i$ after $m$, contradicting $\pi_i\in P$.

Now suppose $y\le z$.
The parent $j^*=\pi_y$ belongs to $[m+1,y-1]$, so $X_{j^*}=D_{j^*}$.
At $y$ it beats or ties every column in $P$.
By \eqref{eq:glwstm} each of these comparisons persists on every later row.
Hence $B(i,j^*)=A(i,j^*)\le X_i$ for all $y\le i\le z$, regardless of the provisional values at sources $j\ge y$.
\end{proof}

A parallel OR of $\operatorname{Hit}(j,z)$ over $m<j<z$ now tests whether the window reaches $y$.
An empty OR is false.
A negative test certifies the whole window. We extend it if $z<n$ and finish the last layer otherwise.
After a positive test we must locate the \emph{first} row with a hit.
Binary search could rescan a long prefix of sources at every step.

\subsection{Finding the first hit with one recursive call}\label{app:glwscut}

The procedure $\textsc{Cut}(a,b)$ returns $\min(y,b+1)$.
It starts at $(m+1,z)$ and maintains $a\le y$ and
\begin{equation}
    \operatorname{Hit}(j,i)\text{ is false whenever }m<j<a\text{ and }a\le i\le b .
    \label{eq:glws-invariant}
\end{equation}
Thus a call need only test sources inside $[a,b]$.
Throughout the recursion we keep $X$ fixed and evaluate entries of $B$ on demand.

\myparagraph{One search per source block}
Split $[a,b]$ into consecutive blocks $C_u$ with last rows $e_u$.
For each $C_u$, one search on its columns tests \emph{all} later endpoints $e_v$.
A minimum at most $X_{e_v}$ certifies a hit.
At $e_u$ itself, we directly test the sources in $C_u$ strictly before $e_u$.

If any source in $C_u$ has an inexact value, the rectangle of $B$ may violate \eqref{eq:tm}.
By \cref{lem:guarded} below, a search still returns legal columns in $O(N)$ work and $O(\log^\beta N)$ span for total dimension $N$, with $\beta=1$ for \cref{thm:main} and $\beta=2$ for \cref{thm:basic}.
We show that a search with an inexact source cannot affect the first flagged block in \cref{alg:glws-cut}.

\begin{algorithm}[htb]
\caption{\textsc{Cut}$(a,b)$ on the current window}\label{alg:glws-cut}
\If{$b-a+1\le2$}{
  \Return the first row hit by a legal source in $[a,b]$, or $b+1$ if none exists\;
}
$t\gets b-a+1$, \quad $s\gets\lceil\sqrt t\rceil$\;
Split $[a,b]$ into blocks $C_1,\ldots,C_\nu$ of length $s$ except possibly the last, with $e_v=\max C_v$\;
\ParFor{each $u=1,\ldots,\nu$}{
  Search $B$ on columns $C_u$ and rows $(e_v)_{v>u}$, skipping an empty row list\;
  \ParFor{each $v>u$}{
    $F_{uv}\gets \operatorname{Hit}(j,e_v)$ for the column $j$ reported on row $e_v$\;
  }
  $F_{uu}\gets\bigvee_{j\in C_u,\ j<e_u}\operatorname{Hit}(j,e_u)$ by parallel reduction\;
}
Compute $F_v=\bigvee_{u\le v}F_{uv}$ for all $v$ in parallel\;
\lIf{no $F_v$ is true}{\Return $b+1$}
$[\ell,e]\gets$ the first block with $F_v$ true, found by a parallel minimum\;
$\rho\gets e+1$\;
\If{$a<\ell$}{
  Search $B$ on columns $[a,\ell)$ and all rows $[\ell,e]$\;
  $\rho\gets$ the first row with a reported hit, or $e+1$ if there is none\;
}
\Return $\textsc{Cut}(\ell,\rho-1)$\;
\end{algorithm}
\FloatBarrier

\myparagraph{Why the first flag is reliable}
If $y>b$, no row has a hit and the call returns $b+1$.
Otherwise let $C_v$ contain $y$.
By \cref{lem:glws-end}, no endpoint before $e_v$ can be flagged.
The witness $\pi_y$ hits $e_v$ and belongs to $[a,y)$ by \eqref{eq:glws-invariant}.
If it lies in a preceding block $C_u$, all sources in $C_u$ are exact.
The search on $C_u$ therefore sees final scores even on later rows, satisfies \eqref{eq:tm}, and reports a hit at $e_v$.
If $\pi_y\in C_v$, the direct test sets $F_{vv}$.
A rectangular search involving any source at or after $y$ reports only to endpoints strictly after $e_v$.
Its answers cannot affect the first flag.

\myparagraph{Why only one recursive call is needed}
Let $[\ell,e]=C_v$ be the first flagged block, so $\ell\le y\le e$.
We must exclude earlier sources before recursing on this block.
Since all sources in $[a,\ell)$ are exact, one search on their columns and every row of $C_v$ finds the first row $\rho$ they hit, with $\rho=e+1$ if there is none.
By \cref{lem:glws-end}, $y\le\rho$.
On $[\ell,\rho-1]$, sources before $a$ are excluded by the old invariant and those in $[a,\ell)$ by the choice of $\rho$.
The child therefore satisfies \eqref{eq:glws-invariant} and returns $\min(y,\rho)=y$.
If $\rho=\ell$, the child is empty and returns $\ell$.
The invariant also justifies the direct tests on intervals of length one or two, completing the induction.

\myparagraph{A window of sixteen states}
Suppose $m=0$, $z=16$, $y=10$, and $\pi_{10}=6$.
The block endpoints are $4,8,12,16$.
Source 6 in $[5,8]$ certifies a hit at 12.
The search on columns $[9,12]$ may use incorrect values, but its only target is 16.
The first flagged block is therefore $[9,12]$.
Searching columns $1,\ldots,8$ on its four rows gives $\rho=10$.
The call on $[9,9]$ returns its sentinel 10, so states 1 through 9 are final.

\myparagraph{Cost of a cut}
There are at most $s=\lceil\sqrt t\rceil$ blocks for $t=b-a+1>2$.
Their concurrent searches use at most $t$ columns in total and at most $s(s-1)/2$ rows counting repeated endpoints.
Since $s^2=O(t)$, they cost $O(t)$ work and $O(\log^\beta(1+t))$ span.
The flag writes, diagonal tests, reductions, forks, joins and one additional search on $[\ell,e]$ fit the same bounds.
So does computing $s$ by binary search.
The one child has at most $s$ rows, giving
\[
 W(t)\le W(\lceil\sqrt t\rceil)+O(t),\qquad
 S(t)\le S(\lceil\sqrt t\rceil)+O(\log^\beta(1+t)).
\]
For $t\ge16$ the child has size at most $t^{3/4}$, so both the sizes and their logarithms decrease geometrically.
Smaller nonbase sizes decrease strictly.
The total is $O(t)$ work and $O(\log^\beta(1+t))$ span.
\FloatBarrier

\subsection{Window lengths and total cost}\label{app:glwsbudget}

Doubling the window length from one to $h$ in each layer can cost $\Theta(\log^2(1+h))$ span even with logarithmic-span searches.
Instead, carry the requested length $q$ from layer to layer, starting at $n$.
A window has $\min(q,n-m)$ rows.
Double $q$ if we reach neither $y$ nor $n$.
After finishing a layer halve the last \emph{requested} length, rounding up, even if the window was shorter.

\begin{algorithm}[htb]
\caption{\textsc{ConvexGLWS}$(D_0,n)$}\label{alg:glws}
$P\gets\{0\}$, \quad $m\gets0$, \quad $q\gets n$\;
\While{$m<n$}{
  \Repeat{$\mathit{found}$ or $z=n$}{
    $z\gets\min\{n,m+q\}$\;
    Compute $X_i,p_i$ by searching rows $[m+1,z]$ on columns $P$\;
    $\mathit{found}\gets\bigvee_{m<j<z}\operatorname{Hit}(j,z)$ by parallel reduction\;
    \lIf{$\neg\mathit{found}$ and $z<n$}{$q\gets2q$}
  }
  $y\gets n+1$\;
  \lIf{$\mathit{found}$}{$y\gets\textsc{Cut}(m+1,z)$}
  \ParFor{$i\in[m+1,y-1]$}{
     $(D_i,\pi_i)\gets(X_i,p_i)$\;
  }
  $P\gets[m+1,y-1]$, \quad $m\gets y-1$, \quad $q\gets\lceil q/2\rceil$\;
}
\Return $D,\pi$\;
\end{algorithm}
\FloatBarrier

Continue the sixteen-state example with layer sizes $9,2,1,4$.
In layer 2 only seven states remain. We halve the requested length 8 to start layer 3 at length 4.
Layer 4 needs one doubling.
\[
\begin{array}{c|r|c|c|c|c}
\text{Layer}&m&\text{Requests}&\text{Endpoints}&y&\text{Next request}\\\hline
1&0 &16 &16 &10&8\\
2&9 &8  &16 &12&4\\
3&11&4  &15 &13&2\\
4&12&2,4&14,16&17&\text{done}
\end{array}
\]

\begin{proof}[Conclusion of the upper bound in \cref{thm:glws}]
By \cref{lem:glws-end,alg:glws-cut}, each outer iteration of \cref{alg:glws} finalizes exactly the next layer.
Row $m+1$ has no legal source inside the window, so the layer is nonempty.
There are exactly $k$ iterations.

We bound the sum of the requested lengths to control work and the number of requests to control span.
Let $b_r$ and $t_r$ denote the first and last requested lengths for layer $r$.
Then $b_1=n$ and $b_{r+1}=\lceil t_r/2\rceil$, including the unused request after the last layer.
The previous layer has size $h_{r-1}\le2b_r$, since $h_0=1$ and $h_{r-1}\le t_{r-1}$ for $r>1$.
A request of length $q\ge b_r$ thus searches at most $q$ rows and $2q$ completed columns.
Including the endpoint test, possible cut and writes, it takes $O(q)$ work and $O(\log^\beta(1+q))$ span.

\myparagraph{Total length}
If layer $r$ required a doubling, the preceding unsuccessful request of length $t_r/2$ ended within the layer.
Thus $t_r/2\le h_r$.
Otherwise $t_r=b_r$.
In either case $t_r\le b_r+2h_r$.
With $Z=\sum_{r=1}^k t_r$, summing and using $\sum_{r=1}^k h_r=n$ gives
\[
   Z\le\sum_{r=1}^k b_r+2n
     \le n+\tfrac12 Z+\tfrac12 k+2n,
   \qquad Z\le6n+k\le7n.
\]
The geometric sum of requested lengths within layer $r$ is less than $2t_r$.
The total over all requests is therefore less than $14n$, proving linear work.

\myparagraph{Number of requests}
If layer $r$ uses $a_r$ doublings, then $2^{a_r}b_r=t_r\le2b_{r+1}$, so
$a_r\le1+\log b_{r+1}-\log b_r$.
Every $b_r$ is at most $b_1=n$ by induction, since a doubled length has half-length below $n$.
Summing gives $\sum_r a_r\le k+\log b_{k+1}-\log b_1\le k$.
Counting one initial request per layer gives at most $2k$ requests.

\myparagraph{Total span}
Pad the sequence of requested lengths $q_j$ with zeros to $2k$ terms.
For $\beta=1$, concavity gives
\[
 \sum_{j=1}^{2k}\log(1+q_j)
 \le 2k\log\left(1+\frac{\sum_j q_j}{2k}\right)
 \le 2k\log(1+7n/k).
\]
This proves the $O(k\log(1+n/k))$ span bound, including $O(k)$ loop overhead.
For $\beta=2$, the concave function $\ln^2(e+x)/(\ln 2)^2$ majorizes $\log^2(1+x)$ for $x\ge0$.
Its second derivative is nonpositive because $\ln(e+x)\ge1$.
The same argument and $n/k\ge1$ give $O(k\log^2(1+n/k))$ span.
\end{proof}
\FloatBarrier

\subsection{Bounding the cost of speculative searches}\label{app:glwsguards}

Monge weights remain Monge after adding the offsets $f(X_j,j)$.
Under \eqref{eq:glwstm} alone a provisional rectangle in \cref{alg:glws-cut} may violate \eqref{eq:tm}.
Even a search whose result we ignore must return legal indices within its budget.

\begin{lemma}[Speculative searches]\label{lem:guarded}
On every fully defined $r\times c$ rectangle with $r,c\ge1$ and constant-time entry access, the algorithms of \cref{thm:basic,thm:main} can each return one valid column per row in $O(r+c)$ work, with respective spans $O(\log^2(r+c))$ and $O(\log(r+c))$.
On convex totally monotone rectangles these columns are the rightmost minima.
\end{lemma}
\begin{proof}
We check the size and order conditions in the original cost proofs, supplying local defaults on failure.
All checks succeed on convex totally monotone inputs.

\myparagraph{Basic search}
Keep the forced answers at $-1$ and $R$ in \cref{alg:walk}.
The walk cannot ascend from the root, takes exactly $8H$ steps and returns a label in $[0,R]$.
Collect up to $H$ distinct pairs on each side in the final scans.
If either list is short, use the first $H$ pairs of the block for both lists.
Only one list is used from each matched block.
Thus \cref{alg:prune} still deletes $H$ distinct columns per match, and the counting argument of \cref{lem:progress} applies.
The checks cost $O(H)$ work and span per block.

The middle-row recursion of \cref{alg:basic} always splits at a legal position.
Its anchor winners are nondecreasing by construction, so \eqref{eq:telescoping} bounds the interpolation work.
For a slab on $g$ rows and at most $g$ columns, give sequential \smawk{} a budget of $Cg$ steps and words for a constant $C$ sufficient on totally monotone inputs.
Check array bounds before access and require a legal output on every row.
On failure or budget exhaustion, fill the slab's answers with its first column.
This costs $O(g)$ including the checks.

\myparagraph{Index construction}
Use the same guarded walk in \cref{alg:index}.
Every label proposes at least one legal row by \eqref{eq:coarse}.
Run guarded basic search on the distinct proposals.
If the returned positions decrease, store one record containing just the first active column for this entire interval and stop the call.
Otherwise \eqref{eq:widths} bounds the sum of the gap widths.

For a gap $J$ in a call on $q$ rows at precision $d$, store its restricted range directly if its width $v$ is at most $64L$.
For larger $v$, the sample alone need not guarantee deletions.
Before recursing on the $u$ survivors, require
\[
  1\le u\le v
  \qquad\text{and}\qquad
  \bigl(|J|\le\lfloor q/2^d\rfloor \ \text{or}\ 32u\le31v\bigr).
\]
On failure, store a terminal record for $J$ containing just the first column of its restricted range.
Every recursive edge now makes the progress required by \cref{lem:path-sum}, and \eqref{eq:precision} preserves the weight inequality of \cref{lem:local-work}.
The order check is a parallel reduction. Each gap needs only a constant-time test after compaction.
These costs fit \cref{lem:local-cost}.
The records still partition the rows, each with a nonempty list of at most $64L$ legal columns, so queries retain their original bounds.

\myparagraph{Block boundaries and recovery}
The guarded indices return a fixed key for each block and row, even when the key is not the true minimum.
By \cref{lem:boundaries}, every call returns an ordered boundary array within the original cost bounds.
Merging the copies of the last block preserves the partition into intervals.
Thus \cref{alg:optimal} still writes to disjoint batches with the same recovery cost.
\end{proof}

\subsection{Span lower bound for black-box updates}\label{app:glwslower}

Given all layer boundaries, we could search every layer concurrently if we knew the column offsets.
We make one layer's minimum determine the \emph{argument} for the next layer's updates.
The proof of \cref{thm:glws} must still allow guesses and repeated probes in parallel branches.

\myparagraph{Encoding a sequence of dependent minima}
Fix a partition into consecutive nonempty layers $P_0=\{0\},P_1,\ldots,P_k$, with $h_r=|P_r|$.
Write $\ell(i)$ for the prescribed layer of state $i$.
The algorithm knows $\ell$ and the formula for the weights.
Set $D_0=0$, $U=n^4$, $C=n^2+1$, and $Q=C(U+1)$.
For each source $j$ the hidden input specifies a map $g_j$ from $\{0,\ldots,U\}$ to itself.
We will encode the recurrence
\begin{equation}
  x_0=0,\qquad x_{r+1}=\min_{j\in P_r}g_j(x_r)
       \qquad (0\le r<k).
  \label{eq:glws-chain}
\end{equation}
Each state $i\in P_r$ will have the same quotient $\lfloor D_i/C\rfloor=x_r$.
The remainder will break ties.

Define
\[
  w(j,i)=Q\bigl(\ell(i)-\ell(j)-1\bigr)^2+(i-j)^2,\qquad
  f(x,j)=C\,g_j\bigl(\gamma(x)\bigr),
\]
where $\gamma(x)=\min\{U,\max\{0,\lfloor x/C\rfloor\}\}$ also defines the update on speculative arguments.
We allow direct scalar probes to any cell $(j,t)$ of the maps, returning $g_j(t)$.
An evaluation of $f(x,j)$ probes the cell $(j,\gamma(x))$.
Each instruction can probe at most one cell.
Several arguments can name the same cell, and we count every occurrence of a probe to it.
All weights and true state values are integers of $O(\log(1+n))$ bits.

For $a<b<c<d$,
\[
\begin{aligned}
 &w(a,d)+w(b,c)-w(a,c)-w(b,d)\\
 &\qquad=2Q\bigl(\ell(b)-\ell(a)\bigr)\bigl(\ell(d)-\ell(c)\bigr)
           +2(b-a)(d-c)>0 .
\end{aligned}
\]
Thus the weights are strictly Monge, as are the scores after adding the source offsets.
At a target $i\in P_{r+1}$, each source in $P_r$ has score at most $CU+n^2=Q-1$.
Every other legal source has score at least $Q$.
Inductively, the scores from $P_r$ are $C\,g_j(x_r)+(i-j)^2$.
Since $0<(i-j)^2<C$, minimizing first selects the smallest $g_j(x_r)$ and then the largest such $j$.
The parent is unique, $d_i=\ell(i)$, and $\lfloor D_i/C\rfloor=x_{r+1}$ as claimed.
Every choice of the maps therefore realizes the same public partition.

\myparagraph{How one answer can affect later probes}
In the strict binary fork-join model there is one initial task, each instruction has at most two control successors, and the control graph orders all conflicting accesses involving a write.
The control graph and values are independent of the topological schedule.
A branch cannot learn the result of an incomparable branch's probe through a shared write, a clock, or a scheduling decision.

To measure the influence of a cell, assign a weight to \emph{each} probe to it.
In execution $T$ let $\delta_T(v)$ count the edges on a longest control path from the root to instruction $v$.
Define the mass of any set $F$ of instructions by
\[
   \mu_T(F)=\sum_{v\in F}8^{-\delta_T(v)} .
\]
There are at most $2^a$ vertices reachable from a given vertex by a path of length $a$, each at least $a$ levels deeper.
The entire execution has mass at most $\sum_{a\ge0}(2/8)^a=4/3$.
All strict descendants of $F$ together have mass at most
$\mu_T(F)\sum_{a\ge1}(2/8)^a=\mu_T(F)/3$.
Counting a vertex reached by several paths more than once preserves this upper bound.

Let $p_T(E)$ be the mass of all instructions probing cells in a set $E$.
\begin{lemma}[Changing one cell]\label{lem:glws-cell}
Let $T,T'$ be executions on inputs differing only at cell $c$.
If $c\notin E$ and no cell of $E$ is probed in $T$, then
\[
       p_{T'}(E)\le \tfrac13 p_T(\{c\}).
\]
\end{lemma}
\begin{proof}
Whenever a task is ready to probe $c$, suspend it immediately before the probe.
Continue running other ready tasks until none remains.
A join waiting for a suspended branch cannot proceed.
All answers seen so far agree, so this partial execution is the same on both inputs.
In particular, the set $F$ of suspended probes has the same control predecessors and depths in both executions.

In $T'$ every remaining instruction outside $F$ has a strict ancestor in $F$.
Otherwise the first exception in topological order would have been ready when the partial execution stopped.
No instruction in the common prefix probes $E$, and the suspended probes all address $c$.
Hence every probe to $E$ in $T'$ is a strict descendant of $F$.
The descendant bound gives
$p_{T'}(E)\le\mu_{T'}(F)/3=\mu_T(F)/3\le p_T(\{c\})/3$.
\end{proof}

\myparagraph{Which cells must be probed}
For sufficiently large $n$, linear work permits fewer than $U$ probes per input.
We construct a sequence of complete inputs, starting with all cells set to $U$.
At stage $r$, $0\le r<k$, one cell in each source layer $P_0,\ldots,P_{r-1}$ has been lowered, fixing $x_r$.
All later cells still hold $U$.
Write $T_r$ for the execution on this input and let
\[
       E_r=\{(j,x_r):j\in P_r\},\qquad M_r=p_{T_r}(E_r).
\]

Even to compute only $D_n$, the algorithm must probe every cell in $E_r$.
Suppose it misses one.
Lower that cell to some $x_{r+1}<U$.
If $r+1<k$, choose $x_{r+1}$ to avoid all arguments probed in $T_r$ at sources in $P_{r+1}$.
This is possible because fewer than $U$ probes were made.
Consequently all cells $(j,x_{r+1})$ for $j\in P_{r+1}$ were missed as well.
Continue through $P_{k-1}$, lowering one missed cell per layer and avoiding the arguments probed in the next layer.
At the last source layer any value below $U$ suffices.
All answers observed in $T_r$ are unchanged, so the execution and output are unchanged.
Yet \eqref{eq:glws-chain} changes $\lfloor D_n/C\rfloor$ from $U$ to a value below $U$, a contradiction.

\myparagraph{Forcing the probes to greater depth}
To construct the next input for $r<k-1$, change just \emph{one} cell $c\in E_r$.
Choose one whose probes have minimum total mass, so $p_{T_r}(\{c\})\le M_r/h_r$ even counting repeated probes.
Lower its value to an $x_{r+1}<U$ that avoids all arguments probed at sources in $P_{r+1}$ during $T_r$.
This choice fixes the next execution $T_{r+1}$.
Since $T_r$ probed no cell in $E_{r+1}$, \cref{lem:glws-cell} gives
\[
      M_{r+1}\le \frac{M_r}{3h_r}.
\]
The factor three forces the mass to decrease even for a layer of size one.

\begin{proof}[Conclusion of the lower bound in \cref{thm:glws}]
Use the single input of the last execution $T_{k-1}$ and let $S$ be its span.
All $h_{k-1}$ cells in $E_{k-1}$ must be probed there, each contributing at least $8^{-S}$ to the mass.
Since $M_0\le4/3$ and $h_0=1$, we obtain
\begin{equation}
 h_{k-1}8^{-S}\le M_{k-1}\le
  \frac{4/3}{3^{k-1}\prod_{r=0}^{k-2}h_r},
 \qquad
 8^S\ge \tfrac34 \prod_{r=1}^{k-1}(3h_r).
 \label{eq:glws-mass-product}
\end{equation}
For $k\ge2$, choose $h_1=\cdots=h_{k-1}=\lfloor n/k\rfloor$ and let $P_k$ take the remaining states.
As $3\lfloor n/k\rfloor\ge 1+n/k$ and $k-1\ge k/2$, taking logarithms yields
$S=\Omega(k\log(1+n/k))$ even for the last value alone.
For $k=1$, the parent of $n$ is known but writing $n$ answers takes $\Omega(\log(1+n))$ span by binary fan-out.
\end{proof}

\myparagraph{An arbitrary supplied partition}
For prescribed layer sizes, $3h_r\ge1+h_r$ in \eqref{eq:glws-mass-product} gives a lower bound proportional to $\sum_{r=1}^{k-1}\log(1+h_r)$.
Explicit output also costs $\Omega(\log(1+h_k))$ span.
Together with \cref{sec:glws}, the larger bound gives tight worst-case span $\Theta(\sum_{r=1}^k\log(1+h_r))$ for any supplied partition.

\myparagraph{Scope of the oracle argument}
Each $g_j$ needs at most one exception to the default $U$, so $O(n)$ private words suffice.
A larger polynomial $U$ handles any fixed polynomial probe budget with $O(\log(1+n))$-bit values.
The exceptional arguments must remain private. The proof does not apply to the fixed update $f(x,j)=x$.

\end{document}